\documentclass[11ptaps,pra,superscriptaddress,twocolumn,showpacs,nofootinbib,floatfix]{revtex4-2}
\usepackage{changes} 

\usepackage{graphicx}
\usepackage{subfigure}
\usepackage{amsthm}
\usepackage{amssymb}
\usepackage{amsmath}
\usepackage{verbatim}
\usepackage{dcolumn}
\usepackage{bm}
\usepackage{float}
\usepackage{booktabs}
\usepackage{color}
\usepackage[colorlinks=true,citecolor=blue,linkcolor=blue,urlcolor=blue]{hyperref}
\usepackage{xcolor}
\usepackage{dsfont}
\usepackage{longtable}
\usepackage{tabularx}
\usepackage{cancel}
\usepackage{tikz}
\usepackage{braket}
\usepackage[ruled,vlined]{algorithm2e}
\allowdisplaybreaks
\renewcommand{\arraystretch}{2.0}

\begin{document}
\title{Cluster method for the dipole-conserving Bose-Hubbard model}
\author{Binayyak Roy}\email{binayyr@g.clemson.edu}
\affiliation{Department of Physics and Astronomy, Clemson University, Clemson, South Carolina 29634, USA}
\author{Hrushikesh Sable}\email{hsable@vt.edu}
\affiliation{Department of Physics, Virginia Tech, Blacksburg, Virginia 24061, USA}
\author{Sumanta Tewari}\email{stewari@g.clemson.edu}
\affiliation{Department of Physics and Astronomy, Clemson University, Clemson, South Carolina 29634, USA}
\author{Vito Scarola}\email{scarola@vt.edu}
\affiliation{Department of Physics, Virginia Tech, Blacksburg, Virginia 24061, USA}
\date{\today}
\begin{abstract}
We apply a cluster Gutzwiller mean-field (CGMF) approach to determine quantum phases of the dipole-conserving Bose-Hubbard model, treating correlated hopping processes within finite clusters exactly while incorporating intercluster processes through self-consistent bond fields. This framework captures short-range quantum correlations associated with dipole-conserving hopping while remaining computationally tractable in one and two dimensions. In one dimension, we characterize the ground-state phase diagram, identifying a dipole Mott (d-Mott) phase, an integer-filling dipole-coherent regime consistent with a dipole Luttinger liquid, and a noninteger-filling dipole supersolid phase exhibiting dipolar coherence and periodic density modulation. Cluster-size scaling reveals the systematic evolution of the d-Mott phase boundary as the fraction of exactly treated correlated hopping processes increases. Extending the analysis to two dimensions, we identify d-Mott, integer-filling dipole-condensed, and noninteger-filling dipole-coherent regimes. The finite-cluster calculations further reveal substantial shifts in the phase boundaries with increasing cluster size, highlighting the role of intracluster quantum correlations. Our results demonstrate the applicability of CGMF method to exotic dipole-conserving lattice models, and provide a systematic framework for investigating their ground-state phase structure beyond conventional mean-field theories.
\end{abstract}
\maketitle

\section{Introduction}
\label{sec:introduction} 
\begin{figure}[t]
    \centering
    \includegraphics[width=0.9\linewidth]{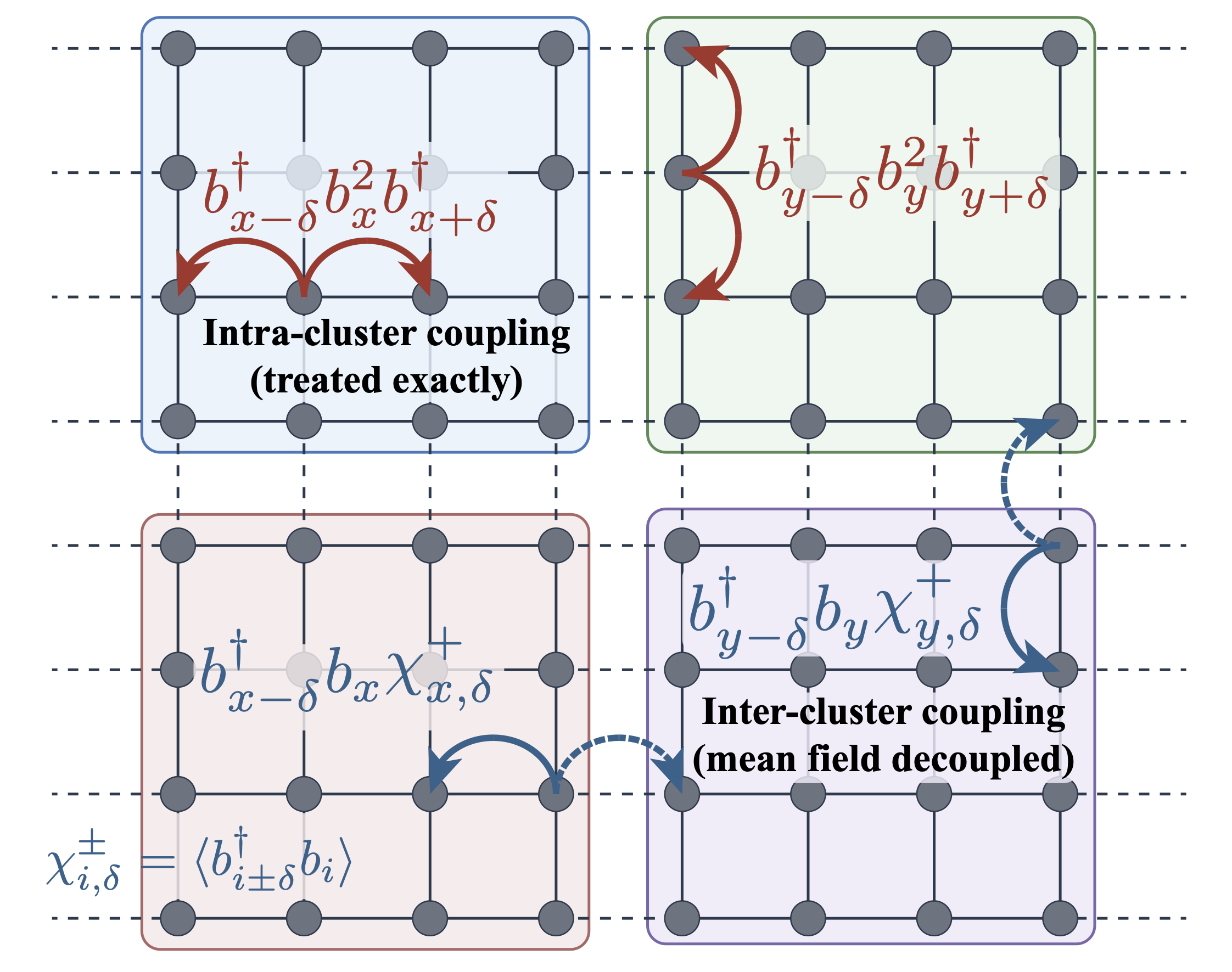}
    \caption{
     Schematic of the cluster decomposition used in the cluster Gutzwiller mean-field approach. The lattice is tiled with rectangular clusters. The solid red arrows indicate the correlated dipole-hopping processes in the dipole-preserving Bose-Hubbard model (see Eq.~\eqref{eq:dipole_bhm_hamil}), and these terms inside the cluster are treated exactly. 
     The hopping terms that straddle across a cluster boundary are instead mean-field decoupled, as shown for the $x$- and $y$-directed hopping processes in the lower panels. In these intercluster terms, the contribution from the neighboring cluster is replaced by the corresponding self-consistent bond field $\chi_{i,\delta}^{\pm}$, indicated schematically by the dashed blue arrows, where $i=x,y$.
    } 
    \label{fig:cgmf_schm}
\end{figure}
 
Interacting quantum lattice models provide a central framework for understanding collective phenomena in condensed-matter systems and ultracold atomic gases \cite{lewenstein_2007,bloch_2008}. Despite the apparent simplicity of lattice Hamiltonians, the dimension of the many-body Hilbert space grows exponentially with system size, restricting exact diagonalization (ED) to relatively small lattices. Analytical approaches are generally limited to integrable limits or perturbative regimes \cite{sachdev_2011}, while conventional mean-field approximations neglect spatial quantum correlations and become less reliable in low-dimensional and strongly correlated systems. Numerically controlled methods also face important limitations. Quantum Monte Carlo methods are highly effective only for sign-problem-free Hamiltonians \cite{troyer_05,pan_22}, while tensor-network methods in two and higher dimensions require computationally expensive contractions \cite{orus_14,orus_19}. These limitations motivate approximate methods that remain tractable in higher dimensions while retaining the dominant short-range quantum correlations. 

The Gutzwiller variational method is one such approach. In its simplest form, the many-body wave function is approximated by a direct product of single-site states, reducing the lattice problem to a set of local Hamiltonians coupled through self-consistently determined mean fields. For the Bose-Hubbard model (BHM), this approximation captures the competition between particle delocalization and on-site interactions and reproduces the qualitative structure of the superfluid (SF) to Mott-insulator (MI) transition \cite{rokshar_1991,krauth_1992,sheshadri_1993}. Its low computational cost has enabled applications to conventional and extended BHMs \cite{goral_2002,scarola_2005,suthar_20}, disordered lattices \cite{buosante_2009, mi_2017}, and non-equilibrium dynamics \cite{Jaksch1998,zakrzewski_2005, KENNETT2013,Yan2017b,sable_2023} to list a few.

The simplicity of the single-site Gutzwiller mean-field approximation is, however, accompanied by an important limitation. Its product-state structure neglects spatial correlations between different sites. Consequently, it generally underestimates quantum fluctuations. Several methods have been developed to improve upon this description. For example, quantum fluctuations can be systematically quantized around the Gutzwiller saddle point, providing access to correlation functions, density fluctuations, and the superfluid stiffness beyond static mean-field theory \cite{Sheshadri1993,caleffi_2020}. Such approaches demonstrate that the Gutzwiller state can provide a useful reference state for more complete many-body descriptions. 

A complementary strategy is to replace the single lattice site by a spatial cluster or a supercell. In the cluster Gutzwiller mean-field method (CGMF), the lattice is partitioned into nonoverlapping clusters, as shown in Fig.~\ref{fig:cgmf_schm}, and the many-body state is approximated by a direct product of cluster states. Hamiltonian terms supported entirely within a cluster are treated exactly, while terms connecting different clusters are decoupled using self-consistent boundary fields \cite{buonsante_04,yamamoto_09a, pisarski_11,mcintosh_12,pekker_2012,luhmann_13, bai2018,soumik_2022}.  
The cluster state can therefore retain arbitrary correlations among its constituent sites. 
The method thus provides a useful compromise between computationally inexpensive single-site mean-field theory and more demanding many-body techniques. 

Note that the replacement of a single-site reference problem by a cluster has been employed in both static and dynamical mean-field frameworks for fermions. In cluster extensions of dynamical mean-field theory, the cluster is embedded in a self-consistently determined dynamical bath, thereby incorporating both intracluster spatial correlations and temporal fluctuations \cite{biroli_04,maier_05,potthoff_18}. The CGMF method considered here corresponds instead to a static cluster construction, where the surrounding lattice is represented by static self-consistent mean-fields. 

The cluster geometry becomes especially important when the elementary processes in the Hamiltonian extend over several lattice sites. A prominent example is the dipole-preserving BHM, in which both the total particle number and the lattice dipole moment are conserved. Dipole conservation strongly restricts the motion of isolated particles, while permitting collective transport through composite dipolar excitations. These kinetic constraints give rise to unconventional many-body phenomena, including fractonic behavior \cite{khemani_2020_localization,zechmann_2023_dynamical,will_2024, adler_2024_observation}, Hilbert-space fragmentation \cite{rakovszky_2020_statistical,sala_2020_ergodicity}, anomalous transport \cite{boesl_2024,oh_2024, will_2024}, and quantum Hall-like states \cite{sable_2026}. The ground-state phase structure of such models has been investigated primarily in one dimension using analytical arguments and numerically controlled methods, including density-matrix renormalization group (DMRG) calculations \cite{lake_2023_dipole,liu_25}. However, a quantitatively controlled characterization of the corresponding phase structure and the role of quantum fluctuations is lacking. In this work, we demonstrate the CGMF method adapted for the dipole preserving BHM and find the dependence of the phase boundaries and quantum phases therein as the cluster sizes are increased. 

This paper is organized as follows. In Section~\ref{sec:cgmf_method}, we discuss the core principle of the CGMF method and its algorithm. Next in Section~\ref{sec:cgmf_dbhm}, we discuss the application of the CGMF method to the dipole conserving BHM, highlighting the mean-field decompositions and the observables utilized to characterize the quantum phases. Once the theory and the method is discussed, we present first the 1D results in Section~\ref{sec:1d_results} followed by the 2D analysis in Section~\ref{sec:2d_results}. We summarize the key findings in Section ~\ref{sec:conclusion}.

\section{Cluster Gutzwiller mean-field method  }
\label{sec:cgmf_method}

The Gutzwiller approximation provides a computationally efficient variational
description of interacting particles on a lattice \cite{rokshar_1991, krauth_1992, sheshadri_1993, buonsante_2008, trefzger_2011}. 
In its simplest form, the
many-body state is approximated by a direct product of single-site states.
This construction treats local quantum fluctuations exactly within a
truncated on-site Hilbert space, but neglects connected correlations between
different lattice sites. It therefore provides a useful qualitative
description of symmetry-breaking and incompressible phases, although its
quantitative accuracy is limited in low-dimensional systems and near
continuous quantum phase transitions.

The CGMF method systematically improves upon
the single-site approximation by grouping neighboring lattice sites into
nonoverlapping clusters . Quantum correlations among sites belonging to the
same cluster are retained exactly, whereas couplings between different
clusters are treated through self-consistently determined mean fields. 
The
single-site Gutzwiller approximation is recovered when each cluster contains
one site, while increasing the cluster size incorporates correlations over
progressively larger distances. 
The method therefore provides an efficient
intermediate description between single-site mean-field theory and
many-body approaches that retain correlations throughout the entire lattice.

Let the lattice $\Lambda$ be partitioned into a set of disjoint clusters $C$,
\begin{equation}
    \Lambda=\bigcup_C C,
    \qquad
    C\cap C'=\varnothing\quad(C\neq C').
\end{equation}
The cluster Gutzwiller variational state is
\begin{equation}
    \ket{\Psi_{\mathrm{CGW}}}
    =\bigotimes_C\ket{\psi_C}.
    \label{eq:cgmf_ansatz}
\end{equation}
Each cluster state is expanded in the cluster Fock basis as
\begin{equation}
    \ket{\psi_C}
    =\sum_{\bm n_C}C_{\bm n_C}^{(C)}\ket{\bm n_C},
    \qquad
    \ket{\bm n_C}=\bigotimes_{i\in C}\ket{n_i},
    \label{eq:cluster_state}
\end{equation}
where $\bm n_C=\{n_i:i\in C\}$ specifies an occupation-number configuration
within cluster $C$, and
\begin{equation}
    \sum_{\bm n_C}\left|C_{\bm n_C}^{(C)}\right|^2=1.
\end{equation}
The coefficients $C_{\bm n_C}^{(C)}$ depend jointly on the occupations of all
sites in the cluster. Consequently, Eq.~\eqref{eq:cluster_state} retains
arbitrary correlations and entanglement within each cluster, while the
direct-product form of Eq.~\eqref{eq:cgmf_ansatz} factorizes correlations
between distinct clusters.

To construct the effective cluster Hamiltonian, each term in the full
Hamiltonian is classified according to its spatial support. A term whose
complete support lies within a cluster is retained exactly, whereas a term
whose support intersects more than one cluster is mean-field decoupled. The
effective Hamiltonian for cluster $C$ therefore has the general form
\begin{equation}
    \hat H_C
    =\hat H_C^{\mathrm{intra}}
    +\hat H_{C}^{\mathrm{inter}},
    \label{eq:general_cluster_hamiltonian}
\end{equation}
where $\hat H_C^{\mathrm{intra}}$ contains all intracluster terms and
$\hat H_{C}^{\mathrm{inter}}$ contains the mean-field-decoupled
contributions from processes crossing the cluster boundary. This exact
treatment of intracluster processes allows CGMF theory to capture short-range
spatial correlations that are absent in the single-site approximation
\cite{buonsante_04,pisarski_11,mcintosh_12,luhmann_13, gaur_2024}.

For a product $\hat A_C\hat B_{C'}$ of operators acting on different
clusters, the mean-field factorization is
\begin{equation}
    \hat A_C\hat B_{C'}
    \simeq
    \hat A_C\langle\hat B_{C'}\rangle
    +\langle\hat A_C\rangle\hat B_{C'}
    -\langle\hat A_C\rangle\langle\hat B_{C'}\rangle.
    \label{eq:general_mf_decoupling}
\end{equation}
Equivalently, Eq.~\eqref{eq:general_mf_decoupling} neglects the product of
intercluster fluctuations $\delta\hat A_C\,\delta\hat B_{C'}$. Although the last term
is a constant with respect to the cluster degrees of freedom, it may matter when comparing the energies of distinct
self-consistent solutions.

\begin{figure}
    \centering
    \includegraphics[width=\linewidth]{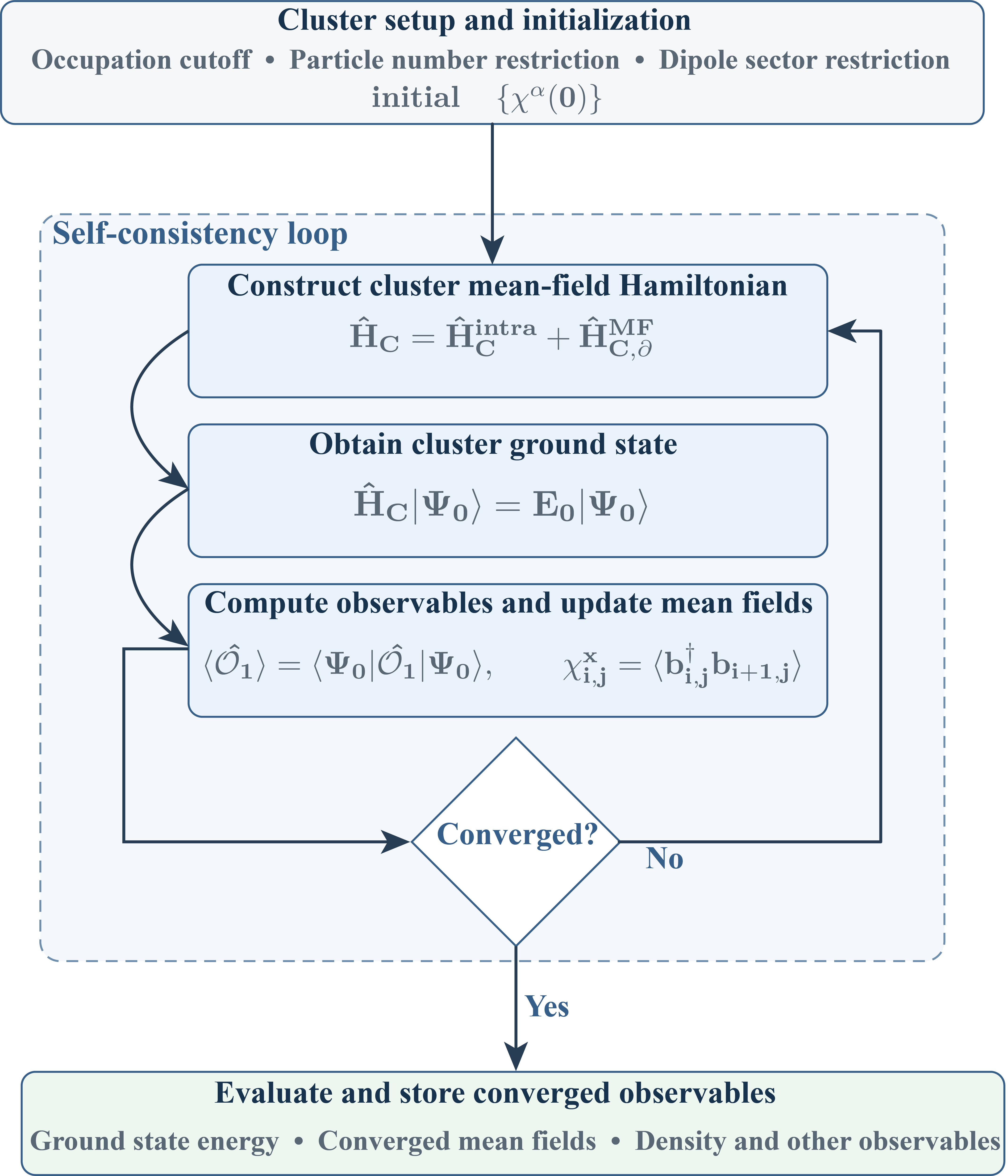}
    \caption{
     Cluster Gutzwiller mean-field algorithm flowchart. The cluster basis is first reduced using the on-site occupation cutoff, fixed particle-number sectors, and the dipole-resolved basis restriction. The effective cluster Hamiltonian is then constructed from exact intra-cluster terms and mean-field decoupled boundary terms, diagonalized to obtain the cluster ground state, and used to update the bond mean fields, and this cycle is repeated until convergence is achieved. 
    }
    \label{fig:CGMF_workflow}
\end{figure}

Starting from an initial set of boundary fields, one constructs $\hat H_C$ for every cluster. Then the ground state of $\hat{H}_C$ is obtained using a cluster solver, for instance, with the ED method. The resulting cluster ground states are used to update the boundary expectation values, and this constitutes one iteration. This procedure is repeated until the fields and energies satisfy the chosen convergence criteria, as summarized schematically in Fig.~\ref{fig:CGMF_workflow}. For a translationally invariant tiling, symmetry-equivalent clusters may be represented by a single effective cluster. More generally, several inequivalent clusters or sublattices must be retained that respects the symmetry of the underlying lattice.  
The converged solution with the lowest variational energy is identified as the CGMF approximation to the ground state of the underlying lattice Hamiltonian.

\section{Application to the dipole-conserving Bose-Hubbard model}
\label{sec:cgmf_dbhm}
In this work, we want to apply the cluster construction to a dipole-conserving Bose-Hubbard
model (dBHM). These models commute with the dipole moment operator, and thus, the single boson hopping terms are not present. Recent experiments in tilted 1D and 2D optical lattice setups have shown that the dipole conserving hopping processes can be realized in strong tilt limits \cite{GUO2021b,scherg_2021_observing, adler_2024_observation, kim2026}
.

We denote a lattice site by the position vector $\bm{x}$ and an
allowed elementary lattice displacement by $\bm{\delta}$. A minimal model is 
\begin{equation}
\begin{split}
    \hat H={}&-J\sum_{\bm{x}}
    \sum_{\bm{\delta}\in\mathcal D}
    \left(
        \hat b_{\bm{x}-\bm{\delta}}^{\dagger}
        \hat b_{\bm{x}}^2
        \hat b_{\bm{x}+\bm{\delta}}^{\dagger}
        +\mathrm{H.c.}
    \right) \\
    &+\frac{U}{2}\sum_{\bm{x}}
        \hat n_{\bm{x}}\left(\hat n_{\bm{x}}-1\right)
    -\mu\sum_{\bm{x}}\hat n_{\bm{x}},
\end{split}
\label{eq:dipole_bhm_hamil}
\end{equation}
where $J>0$ is the amplitude of the dipole-conserving correlated-hopping
process, $U>0$ is the on-site interaction, and $\mu$ is the chemical potential. Here $\hat{b} (\hat{b}^{\dagger})$ is the bosonic annihilation (creation) operator. The three sites
involved in a dipole-conserving process are then
$\bm{x}-\bm{\delta}$, $\bm{x}$, and $\bm{x}+\bm{\delta}$. The set $\mathcal D$ contains the independent lattice directions along which
the elementary process is allowed. In one dimensional (1D) lattice, one may take
$\mathcal D=\{a\bm e_x\}$, whereas on a two-dimensional (2D) square lattice one
may take $\mathcal D=\{a\bm e_x,a\bm e_y\}$, with $a$ the lattice spacing, which we set to unity. 

An elementary process removes two bosons from the central site $\bm{x}$ and
creates one boson at each of the symmetrically displaced sites
$\bm{x}-\bm{\delta}$ and $\bm{x}+\bm{\delta}$. The Hamiltonian conserves the
total particle number,
\begin{equation}
    \hat N=\sum_{\bm{x}}\hat n_{\bm{x}},
\end{equation}
as well as the lattice dipole moment 
\begin{equation}
    \hat{\bm P}
    =
    2\sum_{i=1}^{L}
    (L-i)
    \left(
    \hat{n}_i-\frac{N_C}{L}
    \right) \hat n_{\bm{x}}.
    \label{eq:latt_dip_mom}
\end{equation}
where $N_C$ is the number of particles inside the cluster and $L$ denotes its size. 
The competition
between correlated hopping and on-site interactions is controlled by
$J/U$, while the filling is controlled by $\mu/U$. We study the quantum phases of Eq.~\eqref{eq:dipole_bhm_hamil} by tuning these two parameters. 

For compactness, we define the number-conserving bond operators
\begin{equation}
    \hat{\mathcal B}_{\bm{x},\bm{\delta}}^{-}
    =\hat b_{\bm{x}-\bm{\delta}}^{\dagger}\hat b_{\bm{x}},
    \qquad
    \hat{\mathcal B}_{\bm{x},\bm{\delta}}^{+}
    =\hat b_{\bm{x}+\bm{\delta}}^{\dagger}\hat b_{\bm{x}}.
    \label{eq:dipole_bond_operators}
\end{equation}
The correlated-hopping operator can then be written as
    $\hat b_{\bm{x}-\bm{\delta}}^{\dagger}
    \hat b_{\bm{x}}^2
    \hat b_{\bm{x}+\bm{\delta}}^{\dagger}
    =
    \hat{\mathcal B}_{\bm{x},\bm{\delta}}^{-}
    \hat{\mathcal B}_{\bm{x},\bm{\delta}}^{+}.$
This representation identifies the bond fields
    $\chi_{\bm{x},\bm{\delta}}^{\pm}
    =\left\langle
       \hat{\mathcal B}_{\bm{x},\bm{\delta}}^{\pm}
     \right\rangle$
as the natural mean fields for the dipole-preserving hopping.

For a three-site process that crosses a cluster boundary, the bond-product
factorization is
\begin{equation}
\begin{split}
    \hat{\mathcal B}_{\bm{x},\bm{\delta}}^{-}
    \hat{\mathcal B}_{\bm{x},\bm{\delta}}^{+}
    \simeq{}&
    \chi_{\bm{x},\bm{\delta}}^{-}
    \hat{\mathcal B}_{\bm{x},\bm{\delta}}^{+}
    +
    \hat{\mathcal B}_{\bm{x},\bm{\delta}}^{-}
    \chi_{\bm{x},\bm{\delta}}^{+} \\
    &-
    \chi_{\bm{x},\bm{\delta}}^{-}
    \chi_{\bm{x},\bm{\delta}}^{+}.
\end{split}
\label{eq:dipole_boundary_decoupling}
\end{equation}

To distinguish intracluster and boundary-crossing processes, we define the
three-site support
$S(\bm{x},\bm{\delta})
    =
    \left\{
        \bm{x}-\bm{\delta},
        \bm{x},
        \bm{x}+\bm{\delta}
    \right\}.$
A process is intracluster when its complete support lies within $C$, that is,
$S(\bm{x},\bm{\delta})\subset C$. We denote the support for the boundary hopping processes as
\begin{equation}
    S(\bm{x},\bm{\delta})\in\partial C
    \quad\Longleftrightarrow\quad
    \left|S(\bm{x},\bm{\delta})\cap C\right|=2.
    \label{eq:boundary_support}
\end{equation}
Thus, exactly two
of the three sites lie inside $C$, while the remaining site lies in a
neighboring cluster. 

The effective cluster Hamiltonian is separated into intracluster and
intercluster contributions $\hat H_C=\hat H_C^{\mathrm{intra}}+\hat H_C^{\mathrm{inter}}$, where 
\begin{equation}
\begin{split}
    \hat H_C^{\mathrm{intra}}
    ={}&
    -J
    \sum_{\substack{
        \bm{x},\,\bm{\delta}\in\mathcal D\\
        S(\bm{x},\bm{\delta})\subset C
    }}
    \left[
        \hat{\mathcal B}_{\bm{x},\bm{\delta}}^{-}
        \hat{\mathcal B}_{\bm{x},\bm{\delta}}^{+}
        +\mathrm{H.c.}
    \right]
    \\
    &+
    \sum_{\bm{x}\in C}
    \left[
        \frac{U}{2}\hat n_{\bm{x}}
        \left(\hat n_{\bm{x}}-1\right)
        -\mu\hat n_{\bm{x}}
    \right].
\end{split}
\label{eq:cgmf_intra_hamiltonian}
\end{equation}
and 
\begin{equation}
\begin{split}
    \hat H_C^{\mathrm{inter}}
    ={}&
    -J
    \sum_{\substack{
        \bm{x},\,\bm{\delta}\in\mathcal D\\
        S(\bm{x},\bm{\delta})\in\partial C
    }}
    \Big[
        \chi_{\bm{x},\bm{\delta}}^{-}
        \hat{\mathcal B}_{\bm{x},\bm{\delta}}^{+}
        +
        \hat{\mathcal B}_{\bm{x},\bm{\delta}}^{-}
        \chi_{\bm{x},\bm{\delta}}^{+}
        \\
        &-
        \chi_{\bm{x},\bm{\delta}}^{-}
        \chi_{\bm{x},\bm{\delta}}^{+}
        +\mathrm{H.c.}
    \Big].
\end{split}
\label{eq:cgmf_inter_hamiltonian}
\end{equation}

In Eq.~\eqref{eq:cgmf_inter_hamiltonian}, operator factors associated with a
neighboring cluster are replaced by their mean-field expectation values, so
that $\hat H_C^{\mathrm{inter}}$ acts within the Hilbert space of cluster
$C$. The boundary fields are determined self-consistently from the cluster
ground states. After diagonalizing $\hat H_C$, the bond fields
are updated, and the effective Hamiltonian is then reconstructed until self-consistent solution is obtained. The accuracy of the approximation can be assessed by increasing the cluster
size and comparing observables and phase boundaries, since a larger cluster incorporates more quantum fluctuations.

Note that within the CGMF treatment, the dipole conservation is retained by the intra-cluster correlated hopping processes, while the mean-field boundary terms can mix different cluster dipole sectors. As a result, within each fixed particle-number sector, the low-energy states are determined by dipolar particle-hole fluctuations generated by the correlated hopping together with the mixing of different dipole configurations introduced by the mean-field boundary terms. The cluster Hamiltonian remains block diagonal in the total particle number, and this symmetry is utilized to reduce the computational load of the diagonalization. Further details outlining the basis state reduction due to the underlying symmetries of Eqs.~\eqref{eq:cgmf_intra_hamiltonian} and \eqref{eq:cgmf_inter_hamiltonian}  are discussed in Appendix~\ref{append_b}.

\subsection{Quantum phases and their characterization}
\begin{table*}[t]
    \centering
    \caption{
    Characterization of the phases considered in the dipole-conserving Bose-Hubbard model. Here, $\bar{\chi}$ denotes the dipole bond order parameter.  
    }
    \label{tab:phase_characterization}
    
    \renewcommand{\arraystretch}{1.4}
    
    \resizebox{\textwidth}{!}{
    \begin{tabular}{c c c c c}
        \hline\hline
        
        \textbf{Phase} & \textbf{Order parameter} & \textbf{Number density} &  \textbf{Dipole variance} & \textbf{Charge gap}\\
        
        \hline
        
        d-Mott & $\bar{\chi}=0$ &
        \begin{tabular}[c]{@{}c@{}}
        Uniform filling $n \in \mathbb{Z}$ 
        \end{tabular}
        & Zero & Non-zero \\
        
        \hline
        
        \begin{tabular}[c]{@{}c@{}}
        d-Luttinger / DC \\
        (integer filling)
        \end{tabular}
        & $\bar{\chi}\neq0$ &
        \begin{tabular}[c]{@{}c@{}}
        Uniform filling $n \in \mathbb{Z}$ 
        \end{tabular}
        & Non-zero & Non-zero \\
        
        \hline
        
        \begin{tabular}[c]{@{}c@{}}
        d-Supersolid / DC \\
        (non-integer filling)
        \end{tabular}
        & $\bar{\chi}\neq0$ &
        \begin{tabular}[c]{@{}c@{}}
        Non-integer filling $n = p/q$ \\
        In 1D, $q$-period
        density-wave periodicity
        \end{tabular}
       & Non-zero & Zero\\
        
        \hline\hline
    \end{tabular}
    }
\end{table*}

Depending on the hopping strength and the filling, the model in Eq.~\eqref{eq:dipole_bhm_hamil} can support an insulating dipole Mott (d-Mott) phase, an integer filling dipole-coherent phase, and a finite dipole-order phase at non-integer filling \cite{zechmann_2023_fractonic, lake_2022_dipolar,lake_2023_dipole}. These phases can be distinguished within the present calculations using the average particle density $\langle \hat{n} \rangle$, the average dipole-bond order parameter $\bar{\chi}$, and charge compressibility. 

We define the cluster-averaged magnitude of the bond field as 
\begin{equation} 
  \bar{\chi} = \frac{1}{N_{\chi}} \sum_{(\bm{x},\bm{\delta})\in\mathcal I_C} \frac{ \left|\chi_{\bm{x},\bm{\delta}}^{-}\right| + \left|\chi_{\bm{x},\bm{\delta}}^{+}\right| }{2}, 
  \label{eq:average_bond_field} 
\end{equation} where $\mathcal I_C$ denotes the set of position and direction pairs included in the average, and $N_{\chi}=|\mathcal I_C|$ is the number of such pairs. Taking the absolute value before averaging prevents bond fields with different phases or signs from canceling.

In the d-Mott phase, $\langle \hat{n} \rangle$ is commensurate with the cluster size, and the atoms are pinned to the lattice sites due to a large repulsive $U$. Consequently, $\bar{\chi} = 0$ and the phase is incompressible. In the thermodynamic description of this phase, both charge and dipole excitations are non-zero, so there is an energy cost to alter both, particle and dipole sectors. 

Since the cluster Hamiltonian in Eq.~\eqref{eq:cgmf_inter_hamiltonian} mixes dipole sectors, an appropriate measure for the response to dipole fluctuations is the dipole variance, defined as $\langle P^2 \rangle - \langle P\rangle^2$. A non-zero value of the dipole variance implies mixing between different dipole sectors arising due to the dipole excitations. To measure the response to charge fluctuations of a ground state with $N$ particles and in dipole sector $P$, we use the charge gap, defined as
\begin{equation}
    \Delta_c = E(N+1,P)+E(N-1,P)-2E(N,P)
\end{equation}
where $E(N,P)$ denotes the energy of the ground state. In the d-Mott phase, the dipole variance is zero and the charge gap is non-zero.  

At higher $J$, $\bar{\chi}$ becomes non-zero, since the system can overcome the repulsive onsite interaction. In this regime, the system can host dipole excitations over the parent d-Mott phase, 
and we refer to this as a dipole-condensate (DC), implying a condensate of dipoles or particle-hole pair(s). Depending upon the filling, this dipole condensate exhibits different properties.

At integer filling, the DC phase remains charge incompressible. In 1D, this is reminiscent of the Luttinger phase \cite{zechmann_2023_fractonic}, where charge gap remains finite while dipole gap is zero. The density distribution $\langle \hat{n}_i \rangle $ is uniform in this phase. At non-integer filling, the system becomes charge compressible while retaining finite $\bar{\chi}$ . Notably, this region shows a periodic ordering of the density, and altogether with the finite $\bar{\chi}$, resembles the supersolid phase, but for dipoles, thus we refer to it as d-supersolid phase. 
The order parameter combinations used to characterize these regimes are summarized in Table~\ref{tab:phase_characterization}.

\section{Results and Discussions}

We now apply the CGMF method to the 1D and 2D dBHM to study their ground state quantum phases. 
We scale the model parameters by onsite repulsion $U$, thereby examining the phase diagram in the $J/U -\mu/U$ plane.  We also investigate how the phase boundaries evolve with an increasing fraction of the correlated hopping processes treated exactly within the cluster. On a given d-Mott background, the dipole hopping processes lead to excitations consisting of doublons and holons, and thus the number of local occupation states, $N_B$, needs to be sufficiently larger. For instance, to investigate the quantum phases surrounding the $\langle \hat{n} \rangle = 2$ d-Mott region, we require $N_B = 5$. This limits the sizes of the clusters since the Hilbert space dimension grows exponentially with the cluster size. Nevertheless, we extract key properties of the quantum phases of the dBHM through the finite-size cluster studies. 

\subsection{One dimensional results}
\label{sec:1d_results}

We first consider the 1D dBHM, where the ground-state phase structure has been investigated using field theory and DMRG calculations \cite{zechmann_2023_fractonic,lake_2023_dipole}.
At integer filling, these studies identify a transition from a gapped d-Mott phase to a d-Luttinger liquid, in which the dipole excitation gap closes while the charge gap remains finite. At non-integer filling, numerical calculations have identified a compressible regime in which dipolar coherence coexists with density-wave order, referred to as a dipole supersolid \cite{zechmann_2023_fractonic}. The one-dimensional model therefore provides a useful benchmark for assessing the phase structure obtained with CGMF and its dependence on cluster size.

Within the cluster calculation, we therefore track the evolution of the particle density, bond field, the dipole variance and the charge gap, and compare the resulting phase boundaries across different cluster sizes. We first examine the phase diagram and the corresponding order parameters for a representative cluster size, and then use the cluster scaling to estimate how the d-Mott boundary evolves as the fraction of exactly treated correlated hopping processes is increased.

\subsubsection{Ground state phase diagram}
\label{sec:1d_phase}
\begin{figure}[ht]
    \centering
    \includegraphics[width=\linewidth]{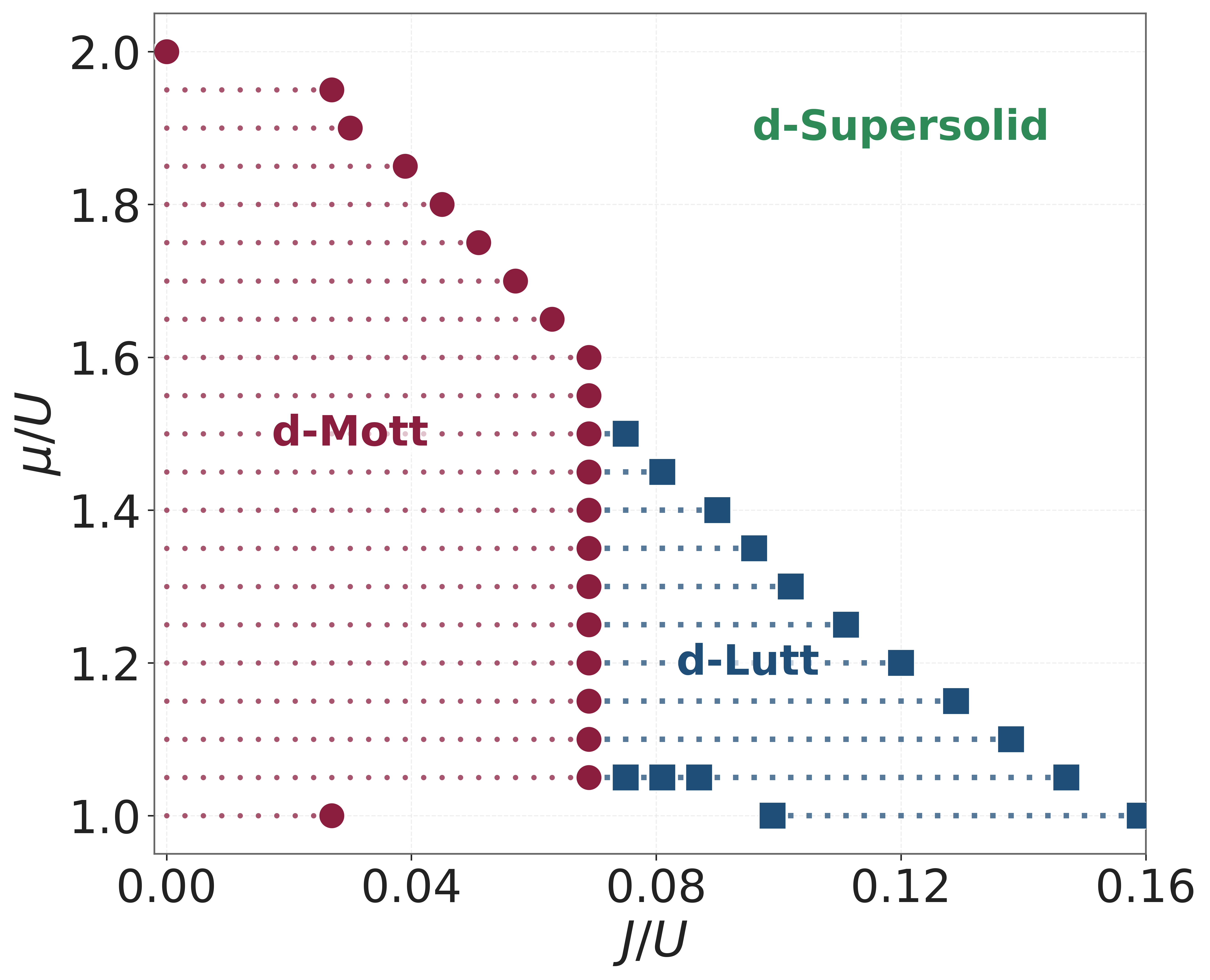}
    \caption{ Grand-canonical phase diagram of the 1D dBHM obtained using a $9\times1$ cluster. The shaded red region denotes the $n=2$ dipole Mott (d-Mott) phase.
    The shaded blue region denotes the finite-$\chi$ regime at $\langle \hat n\rangle=2$, consistent with the d-Luttinger regime of the 1D model. Over the central portion of the lobe, approximately $1.1\lesssim\mu/U\lesssim1.6$, the d-Mott boundary is nearly vertical, indicating a transition into this regime at fixed particle number.} 
    \label{fig:1d_phase}
\end{figure}

Figure~\ref{fig:1d_phase} shows the ground state grand-canonical phase diagram obtained using a $9\times1$ cluster.
Since the chemical potential is varied, the phase diagram contains ground states with several different particle densities. Our discussion focuses on the second commensurate d-Mott lobe, characterized by $\langle\hat n\rangle=2$, and on the quantum phases that emerge outside this lobe as $J/U$ and $\mu/U$ are varied.

At small $J/U$, the density is pinned to this integer value and the cluster-averaged bond field vanishes, identifying the d-Mott regime.
For the $9\times1$ cluster, the instability of the d-Mott state occurs at approximately $\left(J/{U}\right)_{{\mathrm{crit}}}
    \simeq 0.069$.
Over the central portion of the lobe, $1.1\lesssim\mu/U\lesssim1.6$, the corresponding phase boundary is nearly vertical. As discussed in Appendix~\ref{append_a}, this behavior can be understood from the mean-field instability of the integer-density state.

Upon crossing the vertical boundary, $\bar\chi$ becomes finite while the average density remains fixed at $\langle\hat n\rangle=2$. The instability is therefore not accompanied by the addition or removal of bosons. Instead, it reflects the development of dipolar particle-hole fluctuations within the same charge sector. This behavior differs from the conventional BHM, where the instability of a Mott state is associated with the condensation of single-particle or single-hole excitations. In the thermodynamic 1D dBHM, the corresponding transition is associated with the closing of the dipole excitation gap while the charge gap remains finite. The resulting phase is a d-Luttinger liquid characterized by algebraically decaying dipole correlations \cite{zechmann_2023_fractonic,lake_2023_dipole}. Since the finite cluster does not directly determine this asymptotic algebraic behavior, we interpret the finite-$\bar\chi$, integer-density region in Fig.~\ref{fig:1d_phase} as a regime consistent with the d-Luttinger phase.

At larger $J/U$, the grand-canonical ground state changes particle-number sector and the average density departs from its commensurate value. Previous calculations associate this non-integer-filling regime with a compressible d-supersolid, in which dipolar coherence coexists with a periodic density modulation \cite{zechmann_2023_fractonic}. We examine the density and charge responses of this regime in the following subsection.

Near the lower and upper ends of the Mott lobe, the phase boundary bends away from the vertical behavior. There, the instability of the Mott phase is accompanied by a change in particle number, corresponding to particle removal for $\mu/U\lesssim1.1$ and particle addition for $\mu/U\gtrsim1.6$.

The separation between the onset of finite $\bar{\chi}$ and the subsequent change in particle density is a central feature of the dipole-conserving model. In contrast to an ordinary single-particle condensate, a finite bond field can develop through the motion of particle-hole dipoles without changing the total charge of the cluster. The cluster method therefore resolves an incompressible dipole-coherent region inside the integer-density lobe rather than identifying the entire lobe with a single Mott phase.

\subsubsection{Characterization of the dipole-coherent phases}
\label{sec:1d_phase_characterization} 
We next characterize the integer- and noninteger-filling dipole-coherent regimes using the site-resolved density, charge gap, dipole variance, and charge compressibility. These observables distinguish the spatially uniform integer-filling regime from the density-modulated, charge compressible noninteger-filling regime. 

\paragraph{Density-wave structure at noninteger filling.}
We first examine the spatial density structure of the non-integer-filling finite-$\bar\chi$ regime. This provides a diagnostic for distinguishing this regime from the integer-filling d-Luttinger regime, where the density remains spatially uniform. 

For a rational average filling $\langle\hat n \rangle=p/q$ with $p$ and $q$ coprime, charge and dipole conservation impose nontrivial constraints on a translation-invariant ground state. In particular, the non-commutativity of lattice translations and center-of-mass conservation enforces atleast a $q-$ fold ground-state degeneracy \cite{seidel2005}. The degenerate ground states are connected via translations. Such filling constraints are compatible with spontaneous translation-symmetry breaking and the appearance of a density modulation. 

\begin{figure}[t] 
  \centering 
  \includegraphics[width=\linewidth]{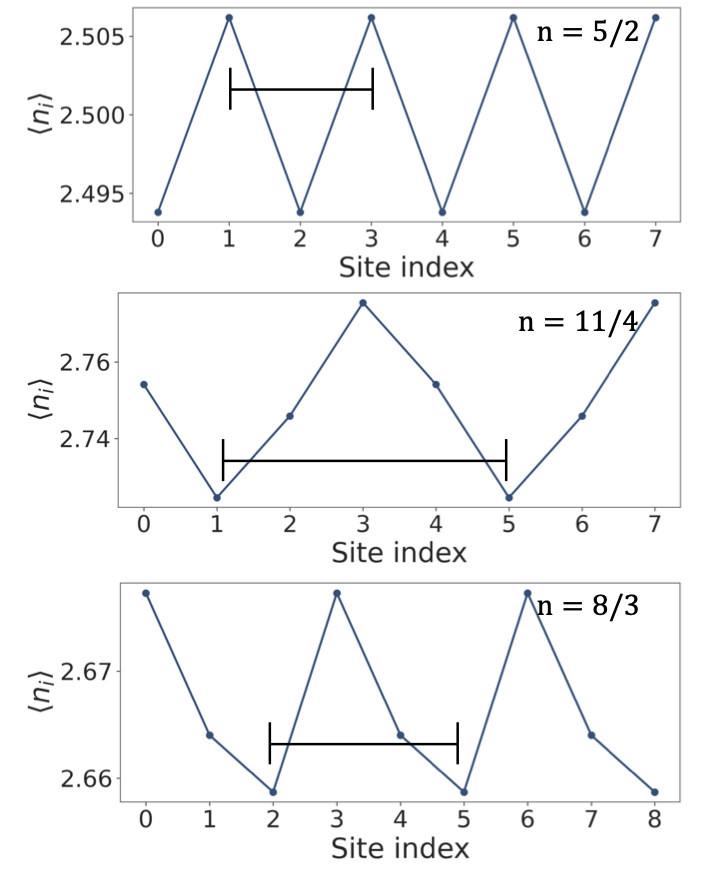} 
  \caption{ Density profiles in the noninteger-filling regime of the one-dimensional dBHM. Results are shown for $\langle\hat n\rangle=5/2$, $11/4$, and $8/3$. The density profiles exhibit periods $q=2$, $4$, and $3$, respectively, matching the denominator of the corresponding reduced filling fraction $\langle\hat n\rangle=p/q$. The horizontal black markers indicate one period of each density modulation. } 
  \label{fig:1d_density_wave_main} 
\end{figure}

Figure~\ref{fig:1d_density_wave_main} shows representative density profiles obtained from finite 1D clusters at the rational fillings $\langle\hat n\rangle=5/2$, $11/4$, and $8/3$. At $\langle\hat n\rangle=5/2$, the density alternates between two values, producing a period-two modulation. At $\langle\hat n\rangle=11/4$, the density profile exhibits a four-site pattern, whereas at $\langle\hat n\rangle=8/3$, the modulation repeats after three sites. Within the accessible clusters, the observed period therefore coincides with the denominator $q$ of the corresponding reduced filling fraction $p/q$. 

The density modulation distinguishes the noninteger-filling regime from the integer-filling dipole-coherent regime, where the density remains spatially uniform. Together with the finite bond field, this periodic density structure provides the spatial-ordering signature of the d-supersolid regime.

\paragraph{Charge gap and dipole variance.}
\begin{figure}[ht]
    \centering
    \includegraphics[width=\linewidth]{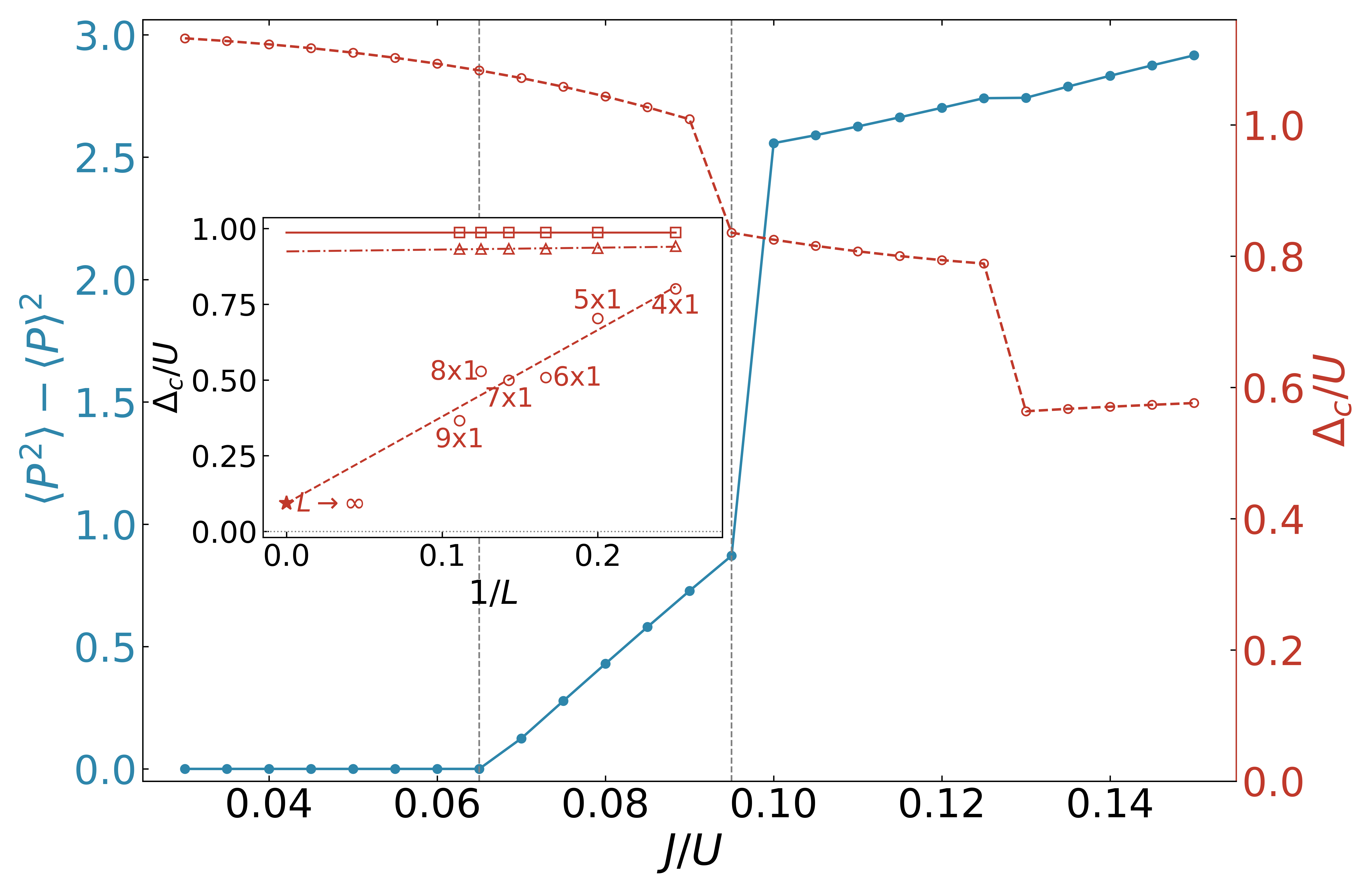}
    \caption{Dipole variance (blue) and charge gap (red) as a function of $J/U$ for $\mu/U = 1.4 $ studied using an $8\times 1$ cluster. The vertical dashed lines at $J/U=0.065$ and $0.095$ mark the transitions into the d-Luttinger and d-supersolid regimes, respectively. The discontinuities in $\Delta_c$ correspond to changes in the ground-state particle-number sector. The inset shows the cluster finite-size scaling of the charge gap in the d-Mott ($J/U=0.035$, squares), d-Luttinger ($J/U=0.072$, triangles), and d-supersolid ($J/U=0.14$, circles) regimes. The charge gap remains nearly independent of cluster size in the d-Mott and d-Luttinger regimes, with extrapolated values close to $U$ in the $L\rightarrow\infty$ limit. In contrast, the charge gap in the d-supersolid regime decreases substantially with increasing cluster size, extrapolating to $\Delta_c/U\simeq0.093$. }
    \label{fig:1D_gap_analysis_dipole}
\end{figure}

We study the behavior of the charge gap and the dipole variance across the quantum phases. These observables provide complementary information about the charge and dipole responses of the three regimes. As depicted in Fig.~\ref{fig:1D_gap_analysis_dipole}, in the d-Mott phase, the variance vanishes, reflecting the vanishing correlations in this phase. In addition, the gap $\Delta_c$ is $\sim U$ as is the case with the Mott phase in the conventional BHM. 

The transition to the d-Luttinger phase is signaled by non-zero dipole variance, while the charge gap still stays finite, implying that the single bosons are not condensed in this phase. Increasing $J/U$ further into the d-supersolid phase increases the variance, but the charge gap starts to decrease. This suppression of the charge gap is consistent with enhanced charge fluctuations and suggests the compressible nature of the d-supersolid phase, as studied next.

\begin{figure}[ht]
    \centering    \includegraphics[width=\linewidth,height=0.6\textheight,keepaspectratio]{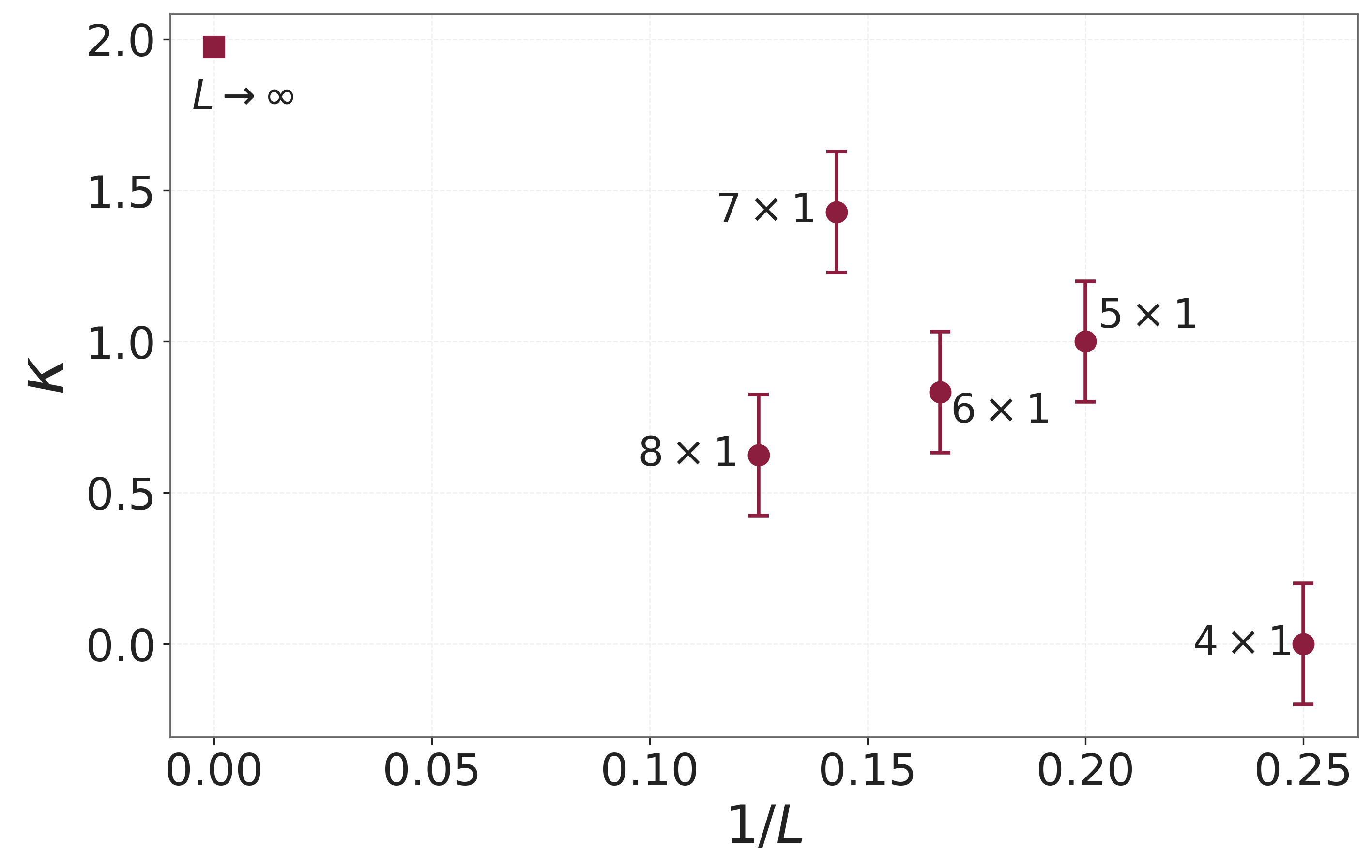}
    \caption{
    Trend of the compressibility in the 1D d-supersolid phase at $\mu^*/U=1.3$ and $J/U=0.14$. The compressibility is evaluated for cluster sizes $L=4$--$8$ and plotted as a function of inverse cluster size $1/L$.  The compressibility in the thermodynamic limit ($L\rightarrow\infty$), indicated by the square, is obtained by extrapolating the linear best fit of the finite-cluster data to $1/L\rightarrow0$, yielding $\kappa = 1.98 \pm 0.36$ in this limit. 
    }
    \label{fig:1d_compressibility_scaling}
\end{figure}

\paragraph{Charge compressibility.}
To further examine the compressible nature of the d-supersolid regime, we compute the charge compressibility 
\begin{equation} 
  \kappa = \frac{\partial\langle\hat n\rangle}{\partial\mu}, \label{eq:kappa} 
\end{equation} 
for several cluster sizes. Figure~\ref{fig:1d_compressibility_scaling} shows the resulting finite-size trend at a representative point in the d-supersolid regime.
The compressibility approaches a non-zero value as the cluster size is increased, supporting the compressible character of the d-supersolid regime. 

The combined behavior of the density profile, dipole variance, charge gap, and compressibility therefore distinguishes the three regimes: the d-Mott phase has a vanishing bond field and suppressed dipole fluctuations; the d-Luttinger regime has finite dipolar fluctuations but remains charge incompressible; and the d-supersolid regime combines a finite bond field, density-wave order, and a finite charge response.

\subsubsection{Finite-cluster particle-number effects} 
\label{sec:1d_particle_number_scaling}
To characterize changes in the cluster particle number, we define the excess occupation relative to the $\langle \hat{n} \rangle =2$ d-Mott state as
\begin{equation}
    \delta N = N_{\mathrm{tot}}-2L,
\end{equation}
where $L$ is the number of sites in the cluster, to study the particle number sectors across quantum phases. 

\begin{figure}[t]
    \centering
    \includegraphics[width=\linewidth]{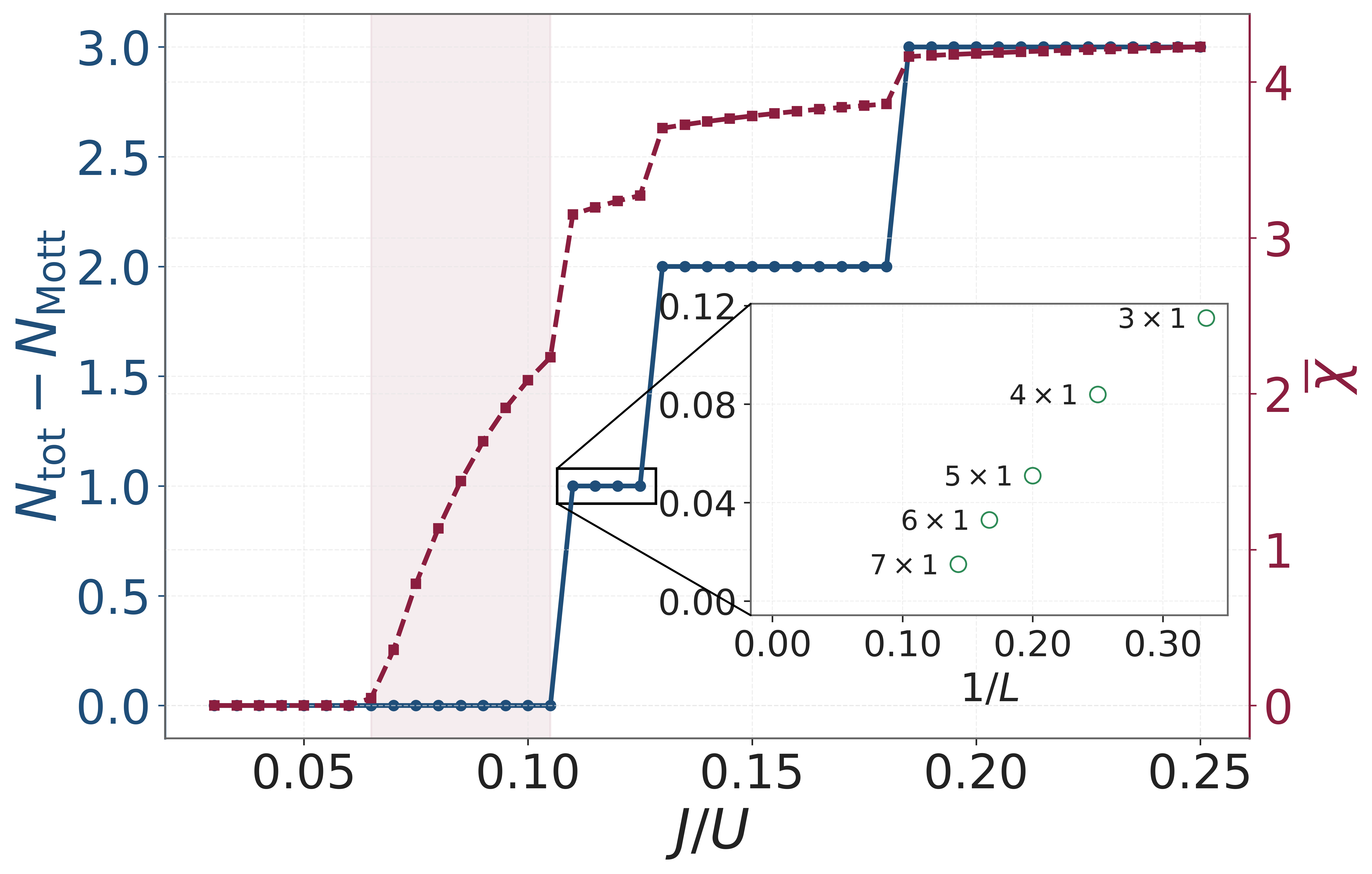}
    \caption{Finite-cluster evolution along a fixed chemical-potential cut parameter space, $\mu/U=1.25$. The main panel shows the cluster-averaged bond mean field $\bar{\chi}$ and the excess particle number $\delta N$ for a $7\times1$ cluster. The shaded region identifies the interval in which $\bar{\chi}\neq0$ while $\delta N=0$, demonstrating the d-Luttinger phase. At larger $J/U$, the finite cluster changes particle number in discrete steps, producing plateaus in $\delta N$. The inset shows the width $\Delta J/U$ of the first $\delta N=1$ plateau as a function of inverse cluster size $1/L$. }
    \label{fig:1d_plateau}
\end{figure}

As shown in Fig.~\ref{fig:1d_plateau}, at weak correlated hopping, $\bar\chi=0$ and $\delta N=0$, corresponding to the d-Mott state. As $J/U$ is increased, $\bar\chi$ first becomes finite while $\delta N$ remains zero. The shaded interval in Fig.~\ref{fig:1d_plateau} is therefore the finite-cluster signature of the integer-filling d-Luttinger regime discussed above. At larger $J/U$, the grand-canonical ground state switches to sectors with $N > 2L$.

Because the total occupation of a finite cluster is discrete, these changes occur in integer steps. Consequently, $\delta N$ exhibits a sequence of plateaus as a function of $J/U$. Such plateaus should not be interpreted as additional thermodynamic phases. Adding one particle to a cluster of length $L$ changes the average density by $1/L$, and the associated granularity must disappear as $L$ is increased.

We quantify this finite-cluster effect using the width $\Delta J/U$ of the first plateau with $\delta N=1$. The inset of Fig.~\ref{fig:1d_plateau} shows this width as a function of $1/L$ for cluster lengths from $L=3$ to $L=7$. The plateau narrows systematically with increasing cluster size, and extrapolation toward $1/L\to0$ is consistent with $\Delta J/U\to0$. 
The particle-number staircase is therefore a finite-cluster artifact that is progressively removed as the cluster is enlarged. 

\subsubsection{Cluster size scaling of the d-Mott boundary} 
\label{sec:1d_cluster_scaling}
A distinct finite-cluster correction arises to the phase boundary based on the fraction of correlated-hopping processes that cross the cluster boundary. Following the cluster-scaling construction of Ref.~\cite{luhmann_13}, we introduce the scaling parameter 
\begin{equation}
    \lambda
    =
    \frac{D_S}
    {D_S+D_{\partial S}},
    \label{eq:lambda_dipole}
\end{equation}
where $D_S$ denotes the number of dipole hopping terms treated exactly within the cluster and $D_{\partial S}$ denotes the number of terms decoupled through the cluster mean field. For the 1D geometry considered here, the two cluster boundaries give $D_{\partial S}=2$. Increasing the cluster length therefore increases the relative fraction of the Hamiltonian terms treated exactly, with $\lambda\rightarrow1$ corresponding to the limit in which boundary mean-field terms become negligible compared with the number of internal terms.

\begin{figure}[t]
    \centering
    \includegraphics[width=\linewidth]{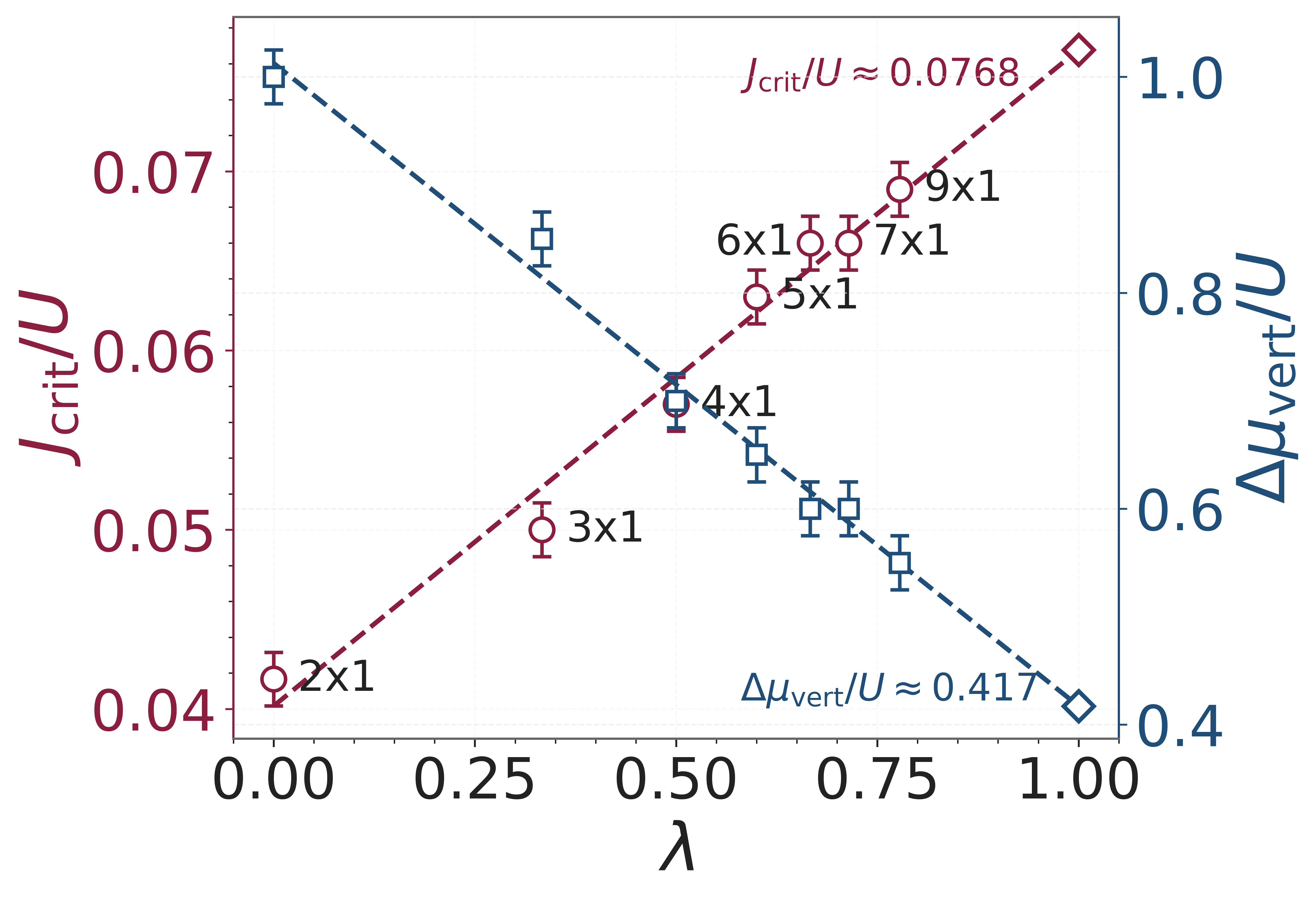}
    \caption{ Cluster-size scaling of the d-Mott critical hopping $J_{\mathrm{crit}}/U$ (red) and of the vertical chemical potential width $\Delta\mu_{\mathrm{vert}}/U$ (blue) in 1D. The critical value (chemical potential width) increases (decreases) systematically with $\lambda$.}
    \label{fig:1d_lambda}
\end{figure}

Figure~\ref{fig:1d_lambda} shows the d-Mott transition point $J_{\mathrm{crit}}/U$ obtained for increasing cluster size as a function of $\lambda$. The critical hopping increases systematically with the fraction of exactly treated dipole bonds. A linear extrapolation to $\lambda=1$ gives
\begin{equation}
    \left.
    \frac{J_{\mathrm{crit}}}{U}
    \right|_{\lambda\rightarrow1}
    \simeq 0.0768 .
\end{equation}
Thus, enlarging the cluster produces a systematic shift away from the small-cluster mean-field result and provides a controlled estimate of the d-Mott instability in the limit of a vanishing relative cluster boundary. 
The extrapolated value is of the same scale as the transition obtained in previous DMRG calculations, although a quantitative difference remains \cite{zechmann_2023_fractonic}.

Increasing the cluster length also modifies the chemical-potential interval over which the d-Mott boundary is nearly vertical. As the critical hopping is shifted toward larger $J/U$, the vertical extent $\Delta\mu_{\mathrm{vert}}/U$ decreases. This trend indicates that intracluster quantum fluctuations modify both the position and the shape of the d-Mott boundary.

Taken together, the 1D results show that relatively small clusters reproduce the qualitative separation among the d-Mott, integer-density dipole-coherent, and non-integer-density regimes. The site-resolved density further distinguishes the non-integer-filling d-supersolid from the spatially uniform d-Luttinger regime. Increasing the cluster size removes the artificial particle-number granularity and provides a systematic estimate of the displacement of the d-Mott boundary.

\subsection{Two-dimensional results}
\label{sec:2d_results}

We next apply the cluster Gutzwiller method to the 2D dBHM. 
In 2D, there can be higher order terms in Eq.~\eqref{eq:dipole_bhm_hamil} (for example, a plaquette hopping term), however, we neglect them and continue considering the minimal model. We investigate the role of increased coordination number and its competition with the interaction energy on the quantum phases. 

In 2D, the smallest extent of a cluster in either of the two spatial directions should be of $3$ sites as that ensures that the cluster consists of atleast one exact dipole hopping term. In particular, the $2\times3$ and $2\times4$ clusters contain exact dipole hopping along one direction, while the $3\times3$ cluster contains exact dipole hopping along both $x$ and $y$, while a $2\times 2$ contains no such term. While this increases the Hilbert space dimension exponentially, we investigate the quantum phases through these finite size calculations. 

\subsubsection{Ground-state phase structure}
\label{sec:2d_phase_structure}

Figure~\ref{fig:3x3_phase_diagram} shows the phase diagram obtained using the $3\times3$ cluster. In Appendix.~\ref{app:2d_clusters}, we discuss finite sized phase diagrams obtained with other cluster sizes. We focus on the second commensurate lobe with average filling $\langle n\rangle=2$.  The phase structure and the phase properties seen in 1D carry over to the 2D case as well. In particular, at small $J/U$, the system is in the gapped d-Mott phase, characterized by integer filling and a vanishing dipole bond field and dipole variance. Increasing $J/U$ from the central part of the lobe produces a integer filling DC phase with average density $\langle \hat{n} \rangle = 2$ but non-zero dipole variance.

At larger $J/U$, the ground-state particle number changes while the dipole bond field remains finite, yielding the non-integer filling DC regime. This regime is ought to be highlighted by the periodic density pattern unlike the uniform filling for a integer filling DC. However, unlike the 1D case, in 2D, the finite clusters considered here are not large enough to resolve this expected density pattern; we discuss this further in Appendix~\ref{append_d}.

\begin{figure}[t]
    \centering
    \includegraphics[width=\linewidth]{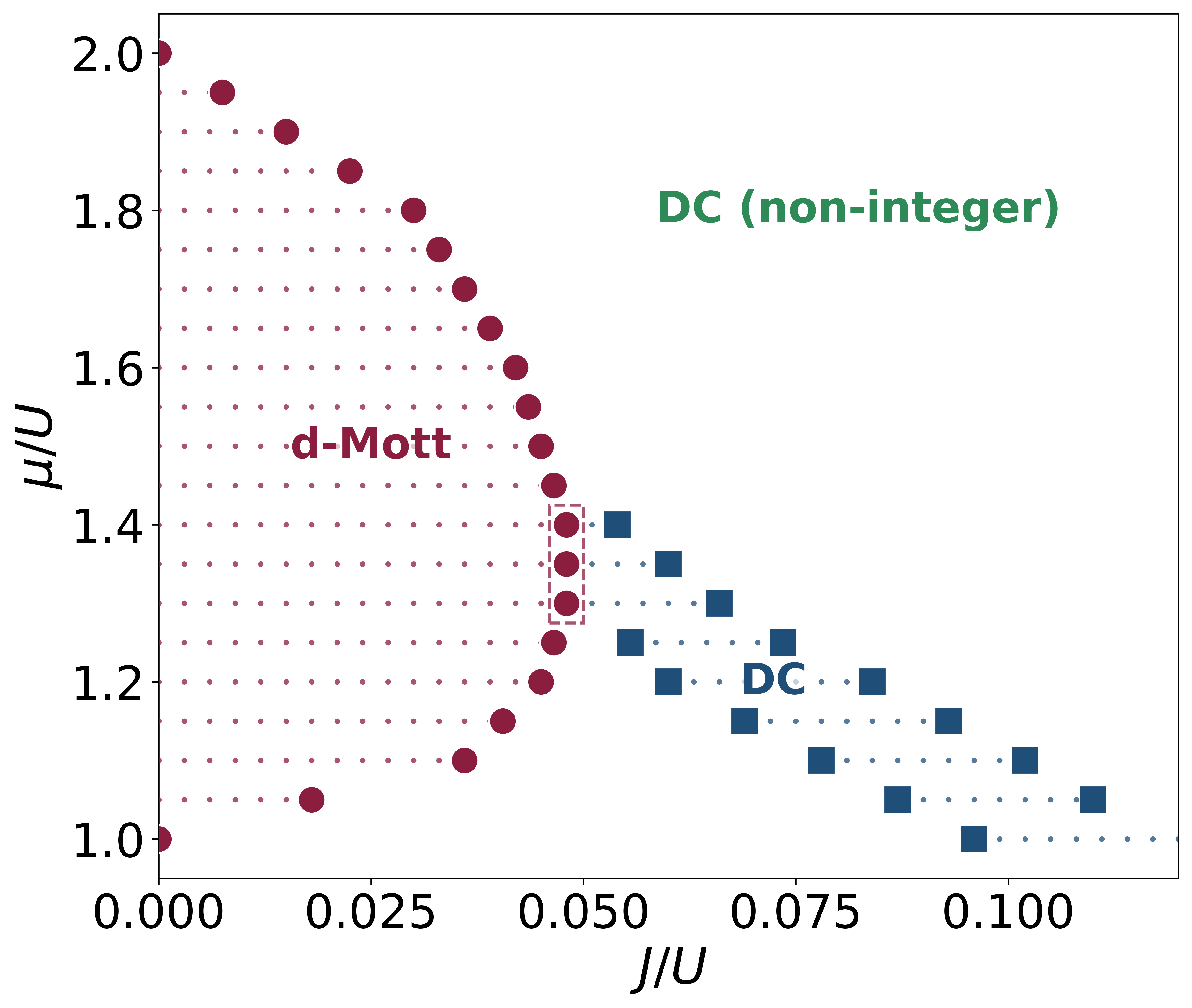}
    \caption{
    Grand-canonical phase diagram of the 2D dBHM obtained using a $3\times3$ cluster. The red region denotes the $\langle n\rangle=2$ d-Mott phase with vanishing dipole bond field. The blue region denotes the integer filling dipole-condensed (DC) regime, where the bond field is finite while $\langle n\rangle=2$. At larger $J/U$, the ground state moves to non-integer filling while retaining a finite dipole order parameter, which we denote as the non-integer filling DC regime. The dashed red lines near the tip are a guide to eye to depict the small vertical phase boundary between the d-Mott to DC phase.  
    }
    \label{fig:3x3_phase_diagram}
\end{figure}
 
\subsubsection{Finite-size scaling}
\label{sec:2d_finite_scaling}
\begin{figure}[t]
    \centering
    \includegraphics[width=\linewidth]{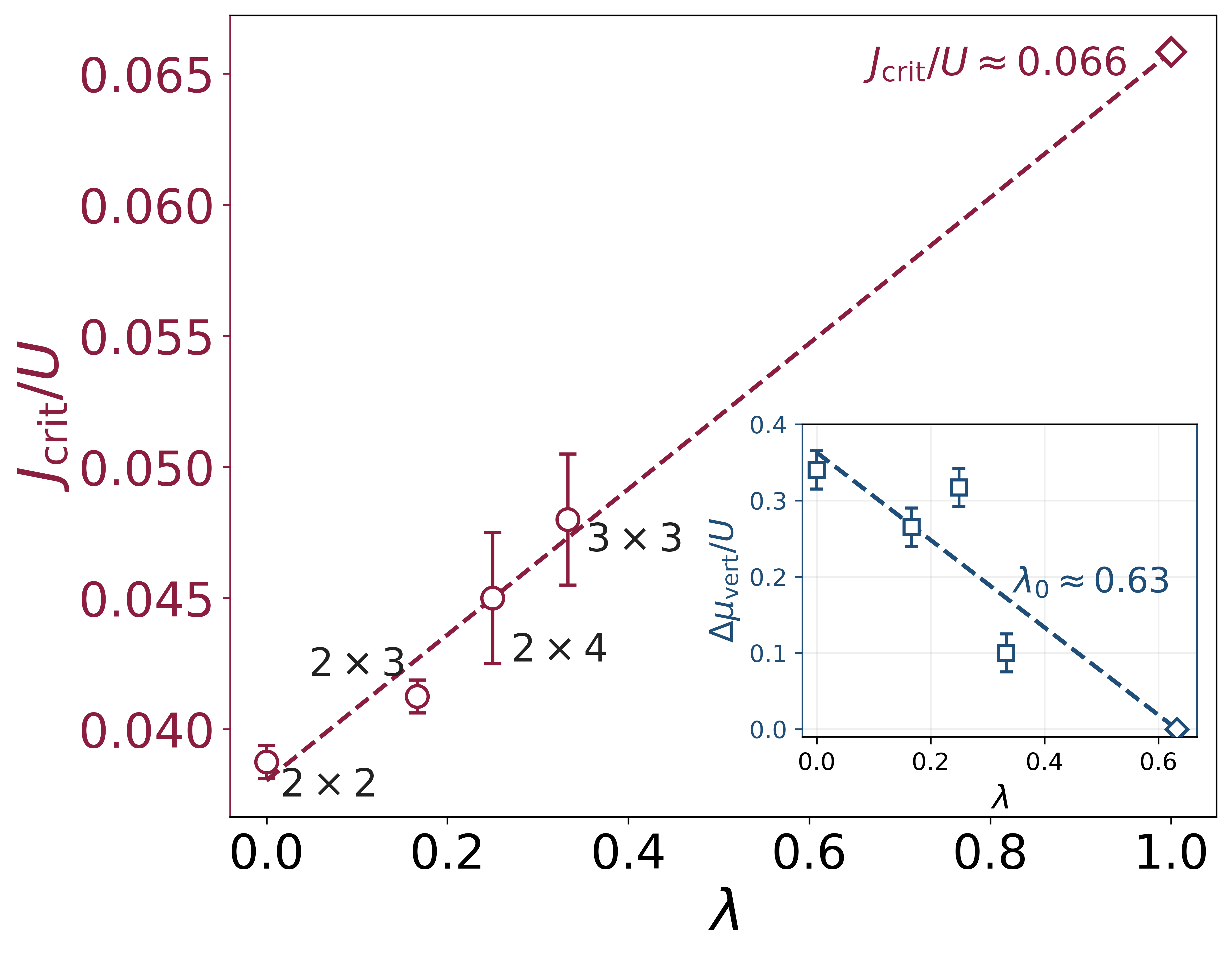}
    \caption{
    Cluster-size scaling of the d-Mott critical hopping at the tip of the $\langle n\rangle=2$ d-Mott lobe in 2D as a function of $\lambda$. The inset shows the width of nearly vertical integer filling DC region. 
    }
    \label{fig:2d_finite_scaling}
\end{figure}

To study the cluster-size dependence of the 2D results, we use the same scaling parameter introduced in Eq.\eqref{eq:lambda_dipole}.
Figure~\ref{fig:2d_finite_scaling} shows the critical hopping at the tip of the $\langle n\rangle=2$ d-Mott lobe as a function of $\lambda$. The critical value increases systematically as the cluster size is increased, and remains below the corresponding 1D value, consistent with the fact that the larger number of correlated hopping processes are available in 2D.  

The inset of Fig.~\ref{fig:2d_finite_scaling} shows the width in $J/U$ of the nearly vertical integer filling DC region. In contrast to the 1D case, this width decreases rapidly as $\lambda$ is increased, and vanishes at $\lambda_0 \simeq 0.63$. 
Thus, within the present cluster scaling, the vertical DC interval disappears well before the $\lambda\rightarrow1$ limit is reached. This suggests that the finite vertical section seen for the smaller clusters is primarily a finite-size effect. The 2D results are instead consistent with the integer filling DC region approaching a constant-density boundary as the cluster size is increased.

Overall, the 2D calculations show that the vertical d-Mott boundary obtained at the mean-field level changes once short-range correlated hopping is treated exactly within the cluster. The d-Mott boundary develops increasing curvature with cluster size, while the vertical integer filling DC interval decreases and is consistent with vanishing under the finite-size scaling considered here. The calculations also show that the non-integer filling finite-$\chi$ regime survives outside the commensurate lobe, although the available cluster sizes are not sufficient to determine its detailed spatial order. Larger two-dimensional clusters and tensor-network based diagonalization solvers will therefore be needed to refine the phase boundaries and to identify the non-integer filling dipolar phase more precisely.

\section{Summary and Outlook}
\label{sec:conclusion}
In this work, we developed a CGMF formulation for the dBHM and applied it to its ground-state phase structure in 1D and 2D. The method treats correlated-hopping processes entirely contained within a cluster exactly, while processes crossing the cluster boundary are decoupled through self-consistent bond fields. It therefore incorporates short-range correlations associated with the elementary three-site hopping process.

In 1D, the calculation distinguishes the d-Mott phase from an integer-density dipole-coherent regime consistent with the dipole Luttinger liquid. At noninteger filling, the coexistence of a finite bond field and a commensurate density modulation supports the identification of a d-supersolid regime. Increasing the cluster size removes the finite size effects and systematically shifts the d-Mott boundary, demonstrating the importance of intracluster quantum correlations.

The 2D calculations identify analogous d-Mott and finite-bond-field regimes within the accessible clusters. However, the chemical-potential width of the integer filling DC decreases rapidly as more correlated-hopping processes are treated exactly. This trend suggests that the charge-incompressible region may narrow to an integer-density contour. The available clusters are not sufficient to establish this thermodynamic-limit behavior or to resolve stable density-wave order at noninteger filling.

Our results thus establish the CGMF as a useful intermediate method for studying constrained bosonic lattice models, providing qualitative phase diagrams from small clusters and systematic improvements through cluster scaling. 

\begin{acknowledgments}

We acknowledge support from ARO (W911NF2210247).  HS and VWS also acknowledge support from AFOSR (FA9550-23-1-0034).
\end{acknowledgments}

\section*{Code availability}
The code used to generate the results in this work, \texttt{dcgmf}, is available in the Zenodo repository ~\cite{dcgmf}. 

\appendix
\section{Symmetry induced reduction of basis states}
\label{append_b}
In this section, we discuss the use of symmetries of the dBHM and incorporating them to reduce the computational complexity by block-diagonalizing in different symmetry sectors. 
\subsection{Particle-number-resolved ground-state search}

The cluster Hamiltonian preserves the total particle number,
\begin{equation}
    [\hat H_C,\hat N_C]=0,
    \qquad
    \hat N_C=\sum_{i\in C}\hat n_i,
\end{equation}
so that the cluster Hilbert space decomposes into independent particle-number sectors,
\begin{equation}
    \mathcal H_C
    =
    \bigoplus_N \mathcal H_C^{(N)} .
\end{equation}
We make use of this block structure by performing the self-consistent calculation independently within each relevant fixed-$N$ sector rather than diagonalizing the unrestricted cluster Hilbert space at once. This reduces the size of the individual eigenvalue problems while still allowing the different particle-number sectors to compete for the ground state.

For fixed $\mu/U$ and $J/U$, each particle-number sector is converged independently. The calculation in sector $N$ gives a self-consistent bond field $\chi_N^\star$
and the corresponding converged energy $E_N[\chi_N^\star]$. Here,
$\chi_N^\star$ represents the complete set of converged bond fields for
that sector, with the bond index suppressed for compactness. Since different
particle-number sectors generally converge to different values of $\chi$,
the ground-state comparison is made using the energy of each sector at its
own self-consistent solution.

We define the converged energy per site of sector $N$ as
\begin{equation}
    \varepsilon_N
    =
    \frac{E_N[\chi_N^\star]}{N_s},
    \label{eq:sector_energy_per_site}
\end{equation}
where $N_s$ is the number of sites in the cluster. The ground-state
particle-number sector is then selected according to
\begin{equation}
    N_{\mathrm{GS}}
    =
    \underset{N}{\operatorname{arg\,min}}\,
    \varepsilon_N ,
    \label{eq:number_sector_selection}
\end{equation}
with
\begin{equation}
    \varepsilon_{\mathrm{GS}}
    =
    \varepsilon_{N_{\mathrm{GS}}}.
    \label{eq:number_sector_ground_energy}
\end{equation}
All observables are subsequently evaluated using the converged wave function and bond fields of the selected sector. This direct comparison of the independently converged sector energies is important for the self-consistent problem.

Near the phase transition, we encounter metastable energy states corresponding to different quantum phases. This issue partly arises because the transition from d-Mott to non-integer DC is accompanied by a sudden change in the density. For such transitions, we notice that the choice of the initial mean-field value $\chi$ determines the converged solution, switching between quantum phases across the phase boundary. For instance, a small initial mean field relaxes the state to the d-Mott, while a large initial mean field value relaxes to the DC state. To resolve this ambiguity, we check the robustness of the converged solution by varying the initial $\chi$.

\subsection{Dipole-resolved basis truncation}
The dipole-conserving structure of the Hamiltonian provides a second route for reducing the many-body basis dimension. 
We use the magnitude of the lattice dipole moment $\hat{\bm P}$ defined in Eq.~\eqref{eq:latt_dip_mom} as a measure of the dipole moment, 
where the factor of two is introduced as a numerical convention so that the dipole labels remain integer-valued for the cluster sizes considered here. For a homogeneous integer-filled configuration, $|n,n,\ldots,n\rangle$, Eq.~(\ref{eq:latt_dip_mom}) gives $\hat{\bm P}=0$.

It is important that $\hat{\bm P}$ is not, in general, a conserved quantum number of the cluster mean-field Hamiltonian. Correlated hopping processes treated exactly inside the cluster preserve the dipole moment. However, a process crossing the cluster boundary is mean-field decoupled, and the resulting cluster operator can connect configurations with different values of $\hat{\bm P}$, as can be noticed from Eq.~\eqref{eq:cgmf_inter_hamiltonian}. However, the dipole label can be used to organize and truncate the Fock basis by restricting to certain sectors.

The physical motivation for this truncation follows from the structure of the low-energy states. In the d-Mott regime, the homogeneous $\hat{\bm P} = 0$ configuration is favored by the onsite interaction, while the relevant low-energy fluctuations are local particle-hole dipoles generated by the correlated hopping. 
Once the d-Mott state becomes unstable and a finite bond field develops, configurations with neighboring dipole labels acquire increased weight.

\begin{figure*}[ht]
    \centering
    \includegraphics[width=\linewidth]{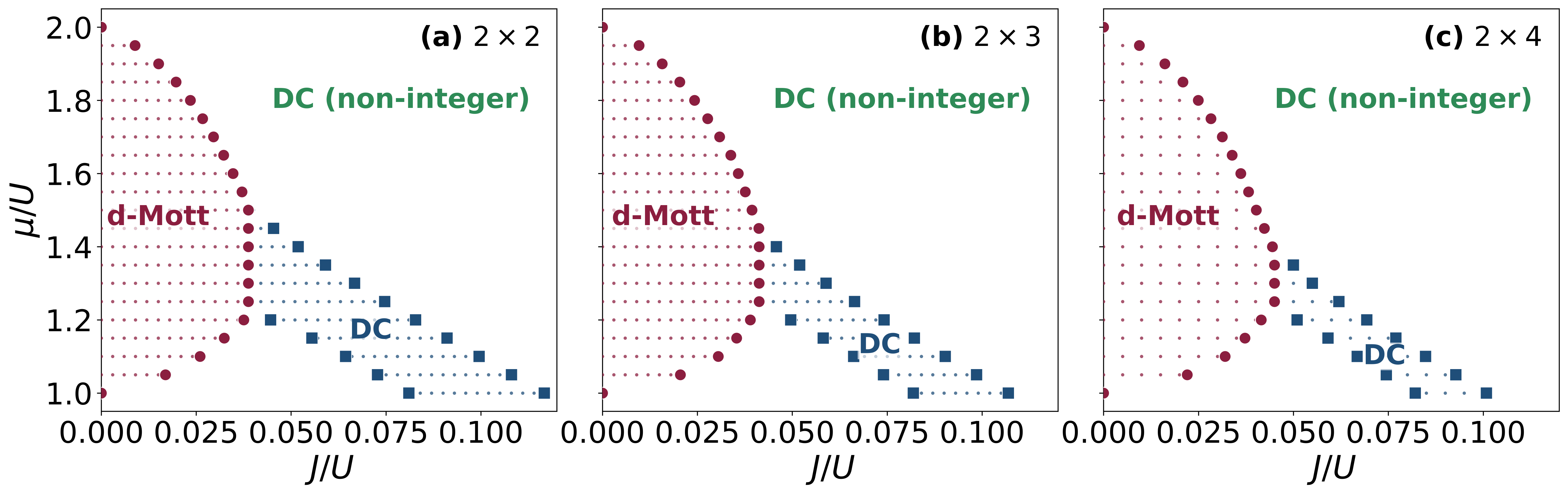}
    \caption{ 
    Two-dimensional phase diagrams obtained using the $2\times2$, $2\times 3$ and $2\times4$ clusters. The shaded red region denotes the $\langle \hat{n} \rangle=2$ d-Mott region, while the shaded blue region shows the integer filling dipole-condensed (DC) regime. With an increase in the cluster sizes, we notice an enhancement of the d-Mott lobe accompanied by the squeezing of the DC region.   
    }
    \label{fig:2d_clusters}
\end{figure*}

We therefore introduce a truncated basis within each particle-number sector,
\begin{equation}
    \mathcal B_{N_C}(P_{\mathrm{cut}})
    =
    \left\{
    |\Phi_\ell\rangle:
    N_\ell=N_C,\;
    |P_\ell|\leq P_{\mathrm{cut}}
    \right\},
    \label{eq:dipole_cut_basis}
\end{equation}
where $P_{\mathrm{cut}}$ is an upper bound of the dipole moment that the basis state can have.

For the two-dimensional clusters, the same one-dimensional dipole definition is applied separately to every row and column of a given Fock configuration. For a row $r$ extending along the $x$ direction, we define
\begin{equation}
    P_x^{(r)}
    =
    2\sum_{i=1}^{L_x}
    (L_x-i)
    \left(
    n_{i,r}-\bar n_r
    \right),
    \qquad
    \bar n_r
    =
    \frac{1}{L_x}
    \sum_{i=1}^{L_x} n_{i,r},
    \label{eq:2d_dipole_x}
\end{equation}
while for a column $c$ extending along the $y$ direction,
\begin{equation}
    P_y^{(c)}
    =
    2\sum_{j=1}^{L_y}
    (L_y-j)
    \left(
    n_{c,j}-\bar n_c
    \right),
    \qquad
    \bar n_c
    =
    \frac{1}{L_y}
    \sum_{j=1}^{L_y} n_{c,j}.
    \label{eq:2d_dipole_y}
\end{equation}
Each two-dimensional Fock state is associated with a set of row and column dipole components. For example, a $3\times3$ cluster has three values of $P_x^{(r)}$ and three values of $P_y^{(c)}$. In our convention, a $2\times4$ cluster similarly has four row components $P_x^{(r)}$ and two column components $P_y^{(c)}$. The total dipole moment along each lattice direction is obtained by summing the corresponding row or column components,
\begin{equation}
    P_x = \sum_{r=1}^{L_y} P_x^{(r)},
    \qquad
    P_y = \sum_{c=1}^{L_x} P_y^{(c)}.
    \label{eq:2d_total_dipole}
\end{equation}
A configuration is retained only when both components of the total dipole moment satisfy the dipole cutoff,
\begin{equation}
    |P_x|\leq P_{\mathrm{cut}},
    \qquad
    |P_y|\leq P_{\mathrm{cut}}.
    \label{eq:2d_dipole_cut}
\end{equation}
Thus, the cutoff is imposed on the total dipole moment along each lattice direction rather than on the individual row and column components. As in the one-dimensional case, these dipole labels are used to truncate the Fock basis rather than to block diagonalize the cluster Hamiltonian.

For the calculations discussed here, retaining
    $P_{\mathrm{cut}}=4$
is sufficient to reproduce the instability of the d-Mott phase and the onset of the finite-$\chi$ regime. At larger $J/U$, the  phase boundary starts to become sensitive to the dipole cutoff choice. This is expected because configurations involving larger dipolar rearrangements become increasingly relevant away from the d-Mott state. 

The dipole cutoff should therefore be regarded as a controlled Hilbert-space truncation rather than an exact symmetry restriction. Its role is analogous to the restriction of weakly occupied Fock configurations in cluster Gutzwiller calculations of conventional bosonic lattice models \cite{luhmann_13}: the computational basis is reduced by retaining those configurations that carry the dominant ground-state weight in the parameter regime of interest. Convergence with respect to $P_{\mathrm{cut}}$ then provides a direct measure of the residual truncation dependence.

In Table~\ref{tab:dipole_weights_restricted}, we present the ground-state weights of different dipole sectors at representative points in each quantum phase. The weights are symmetrically distributed about the $P=0$ sector, reflecting the equal contribution of positive- and negative-dipole sectors and the absence of a net dipole moment in the ground state. The variance, however, shows the correlations between different $P$ sectors outside the d-Mott phase.

\begin{table}[ht]
    \centering
    \caption{Ground-state weight resolved by dipole sector for the
    dipole-restricted calculations. The weight in sector $P$ is
    $W(P)=\sum_{\alpha\in P}|C_\alpha|^2$, where $C_\alpha$ is the
    ground-state coefficient of basis state $\alpha$. 
    }
    \label{tab:dipole_weights_restricted}
    \begin{tabular}{c c c c}
        \toprule
        $P$ &
        d-Mott &
        d-Lutt &
        d-SS \\
        \midrule
        $-4$ & $0$ & $0.005$ & $0$ \\
        $-3$ & $0$                   & $0$       & $0.123$ \\
        $-2$ & $0$ & $0.095$ & $0$ \\
        $-1$ & $0$                   & $0$       & $0.376$ \\
        $0$  & $1.000$             & $0.799$ & $0$ \\
        $1$  & $0$                   & $0$       & $0.376$ \\
        $2$  & $0$ & $0.095$ & $0$ \\
        $3$  & $0$                   & $0$       & $0.123$ \\
        $4$  & $0$ & $0.005$ & $0$ \\
        \midrule $\langle \hat{P} \rangle$ & $0$ & $0$ & $0$ \\ $\langle \hat{P}^2 \rangle - \langle \hat{P}\rangle^2$ & $0$ & $0.4232$ & $2.1110$ \\
        \bottomrule
    \end{tabular}
\end{table}

\section{Mean-field phase boundary of DBHM}
\label{append_a}

In this appendix, we derive the  mean-field instability of the dipole Mott state. The calculation follows the standard perturbative construction used to determine mean-field phase boundaries for the conventional BHM \cite{oosten2001,soumik_2022}, adapted here to the bond-field decoupling of the dipole-conserving hopping term. 

The correlated-hopping operator associated with the three-site support $S(\bm{x},\bm{\delta})$ can be written as \begin{equation} 
  \hat b_{\bm{x}-\bm{\delta}}^\dagger \hat b_{\bm{x}}^2 \hat b_{\bm{x}+\bm{\delta}}^\dagger = \hat{\mathcal B}_{\bm{x},\bm{\delta}}^{-} \hat{\mathcal B}_{\bm{x},\bm{\delta}}^{+}, 
\end{equation} 
where the bond operators are defined in Eq.~\eqref{eq:dipole_bond_operators}. Within the mean-field approximation, their product is decoupled according to 
  $\hat{\mathcal B}_{\bm{x},\bm{\delta}}^{-} \hat{\mathcal B}_{\bm{x},\bm{\delta}}^{+} \simeq{} \chi_{\bm{x},\bm{\delta}}^{-} \hat{\mathcal B}_{\bm{x},\bm{\delta}}^{+} + \hat{\mathcal B}_{\bm{x},\bm{\delta}}^{-} \chi_{\bm{x},\bm{\delta}}^{+} - \chi_{\bm{x},\bm{\delta}}^{-} \chi_{\bm{x},\bm{\delta}}^{+}. $

We consider a spatially homogeneous state and choose the phase of the bond field such that it is real, $\chi_{\bm{x},\bm{\delta}}^{+} = \chi_{\bm{x},\bm{\delta}}^{-} = \chi $. Near the instability of the dipole Mott phase, $\chi$ is infinitesimal. The terms linear in $\chi$ may therefore be treated as a perturbation around the atomic-limit Hamiltonian. 

For a representative nearest-neighbor pair of sites $\bm{x}$ and $\bm{x}+\bm{\delta}$, the unperturbed Hamiltonian is \begin{equation} 
  \hat H_0 = \sum_{\bm{r}\in \{\bm{x},\,\bm{x}+\bm{\delta}\}} \left[ \frac{U}{2}\hat n_{\bm{r}} \left(\hat n_{\bm{r}}-1\right) - \mu\hat n_{\bm{r}} \right]. 
  \label{eq:appendix_unperturbed_hamiltonian} 
\end{equation} 
The mean-field decoupling of the correlated-hopping terms adjacent to this bond produces the perturbation \begin{equation} 
  \hat V = -2J\chi \left( \hat b_{\bm{x}+\bm{\delta}}^\dagger \hat b_{\bm{x}} + \hat b_{\bm{x}}^\dagger \hat b_{\bm{x}+\bm{\delta}} \right). 
  \label{eq:appendix_perturbation} 
\end{equation} The factor of two arises because the bond connecting $\bm{x}$ and $\bm{x}+\bm{\delta}$ participates in two adjacent three-site correlated-hopping processes. Terms quadratic in $\chi$ shift the mean-field energy but do not enter the linearized self-consistency condition determining the instability.

For the dipole Mott state with integer filling $n$, let $m\in\mathbb{N}_0$ denote the on-site occupation-number index. In the homogeneous atomic-limit ground state, the occupation of each site equals the filling, so that $m=n$. The unperturbed two-site ground state can therefore be written as $\ket{\Phi_m}=\ket{m,m}$
with unperturbed energy $E_{m,m}^{(0)} = Um(m-1)-2\mu m.$

The perturbation in Eq.~\eqref{eq:appendix_perturbation} conserves the total particle number of the two-site subsystem. To first order in $\chi$, the only states coupled to $\ket{m,m}$ are the particle-hole configurations 
$\ket{m-1,m+1}, \,\ket{m+1,m-1}$, and their energy
is 
\begin{equation} 
  \begin{split} 
  E_{m-1,m+1}^{(0)} = E_{m+1,m-1}^{(0)} = Um(m-1)+U-2\mu m. 
  \end{split} 
  \label{eq:appendix_dipole_energy} 
\end{equation} 
Consequently, the excitation energy of either particle-hole configuration relative to the dipole Mott state is \begin{equation} 
  E_{m-1,m+1}^{(0)} - E_{m,m}^{(0)} = E_{m+1,m-1}^{(0)} - E_{m,m}^{(0)} = U. 
  \label{eq:appendix_dipole_energy_cost} 
\end{equation} 
The chemical potential cancels because the excited configurations contain the same total number of particles as the unperturbed state. 

Using first-order perturbation theory, the corrected two-site state is 
\begin{equation} 
  \ket{\psi_m} = \ket{m,m} + \sum_{\alpha\neq(m,m)} \frac{ \bra{\alpha}\hat V\ket{m,m} }{ E_{m,m}^{(0)}-E_{\alpha}^{(0)} } \ket{\alpha}. 
  \label{eq:appendix_perturbed_state_general} 
\end{equation} 
Finding the matrix elements and then substituting into Eq.~\eqref{eq:appendix_perturbed_state_general}, and imposing the self-consistency condition on the bond field gives 

\begin{equation} 
  \chi = \frac{4J}{U} m(m+1)\chi + \mathcal O(\chi^2). 
  \label{eq:appendix_linearized_self_consistency_1d} 
\end{equation} 
to first order in $\chi$. A nonzero solution appears when the coefficient multiplying $\chi$ is non-zero. The mean-field instability of the d-Mott phase in 1D is therefore located at 
\begin{equation} 
  \left(\frac{J}{U}\right)_{\mathrm{crit}}^{\mathrm{MF}} = \frac{1}{4m(m+1)} . \label{eq:mean_field_phase_boundary_1d} 
\end{equation} 

For a $d$-dimensional hypercubic lattice, equivalent dipole-hopping processes occur along each of the $d$ independent lattice directions. Under the assumption of an isotropic and spatially uniform bond field, we obtain 
\begin{equation} 
  \left(\frac{J}{U}\right)_{\mathrm{crit}}^{\mathrm{MF}} = \frac{1}{4d\,m(m+1)} . \label{eq:mean_field_phase_boundary_d} 
\end{equation} 

This result is consistent with the mean-field instability obtained for the dBHM in Ref.~\cite{lake_2022_dipolar}. An important feature of Eq.~\eqref{eq:mean_field_phase_boundary_d} is its independence from the chemical potential. The instability is generated by a neutral particle-hole excitation that preserves the total particle number, and its atomic-limit excitation energy is therefore $U$, independent of $\mu$. This explains the nearly vertical portion of the d-Mott boundary observed in the grand-canonical phase diagrams. The result applies within the chemical-potential interval over which the atomic ground state has integer filling $n$, namely 
\begin{equation} 
  U(m-1)<\mu<Um. \label{eq:appendix_atomic_mott_interval} 
\end{equation} 
Near the upper and lower ends of this interval, particle-addition and particle-removal excitations become relevant. The phase boundary can then depart from the vertical mean-field instability derived above.

\section{Finite-cluster evolution of the two-dimensional phase diagram}
\label{app:2d_clusters}

In addition to the discussion of the $3\times3$ cluster in the main text, we compare the phase diagrams obtained from the smaller two-dimensional clusters. These results show how the d-Mott and the DC phase domains change as exact correlated dipole-hopping processes are added within the cluster. 

Figure~\ref{fig:2d_clusters} compares the $2\times2$, $2\times 3$ and $2\times4$ results around the $n=2$ filling. The overall phase structure is the same for all cluster sizes, but there are quantitative differences, namely that the d-Mott region expands while the DC region shrinks when cluster size is increased and more quantum fluctuations are considered. We first consider the d-Mott lobe. Deep in the lobe its boundaries are nearly
independent of cluster size, however, the size dependence grows towards the tip. Larger clusters treat more of the correlated hopping
exactly, and this stabilizes the d-Mott phase. The critical hopping
correspondingly shifts from $J_c/U\approx0.038$ for $2\times2$ to $0.044$ for
$2\times4$. The lobes close with a vertical boundary whose extent shrinks, however, with increasing cluster size. 

Beyond the tip, the $n=2$ DC region forms a narrow strip that bends towards
smaller $\mu/U$. The transition from the d-Mott to DC occurs through a vertical phase boundary, and we notice that the extent,
$\Delta\mu_{\rm vert}/U$, becomes smaller. Elsewhere on the lobe boundary,
$\chi$ becomes nonzero together with a change in density. For the $2\times2$
cluster the vertical boundary spans $1.21\lesssim\mu/U\lesssim1.53$, while for $2\times3$ it spans $1.22\lesssim\mu/U\lesssim1.46$. The vertical
boundary thus becomes shorter even though the lobe is wider at any fixed $J$
inside it, because the larger cluster sustains the d-Mott phase up to a larger
$J_c$, where the two edges have come closer together.

\section{Non-integer filling DC regime}
\label{append_d}

\begin{figure*}[!h]
    \centering
    \begin{minipage}[t]{0.5\textwidth}
        \centering
        \raisebox{0.5cm}{
            \includegraphics[width=\linewidth]{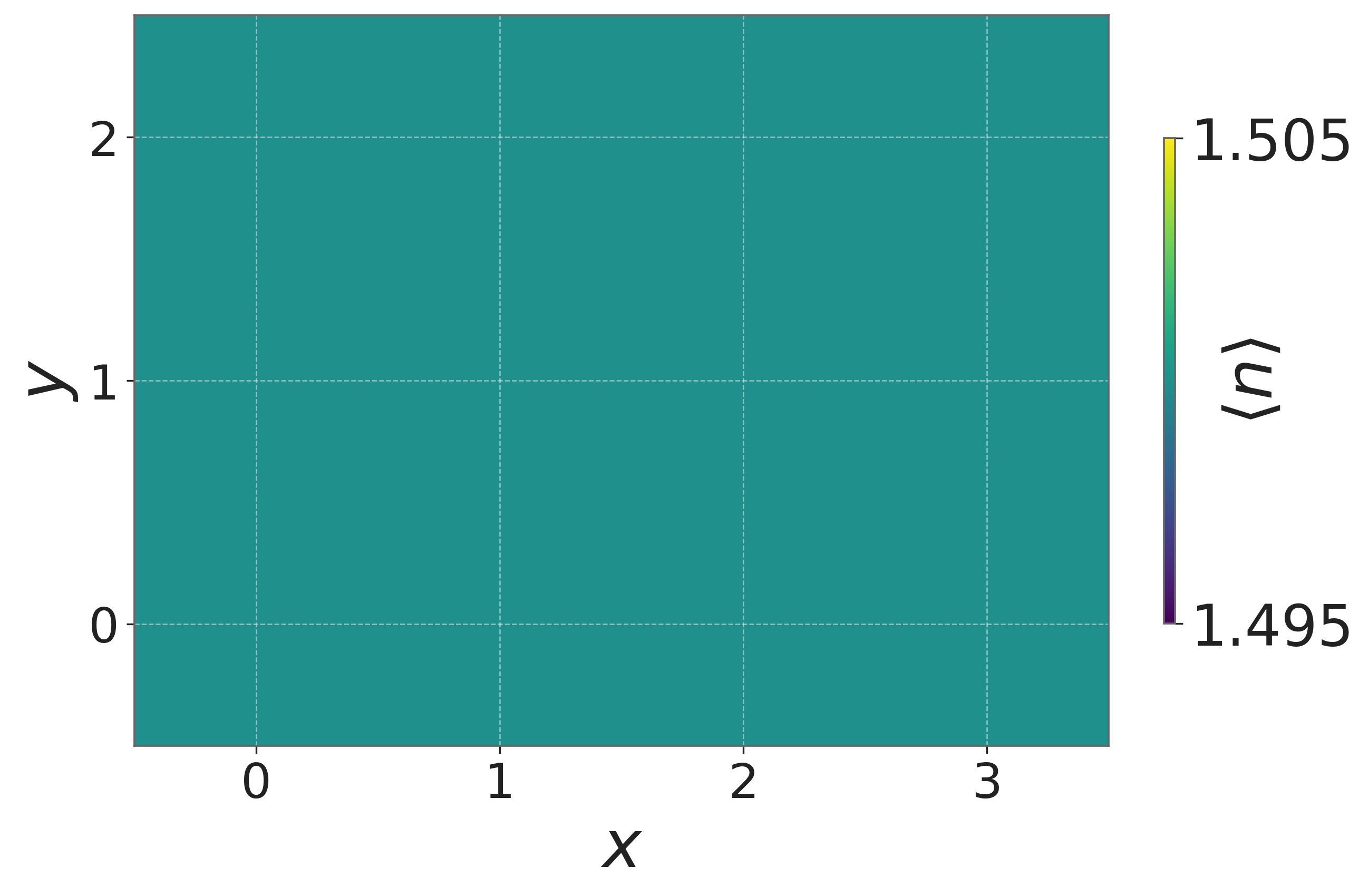}
        }
    \end{minipage}
    \hfill
    \begin{minipage}[t]{0.48\textwidth}
        \centering
        \includegraphics[width=\linewidth]{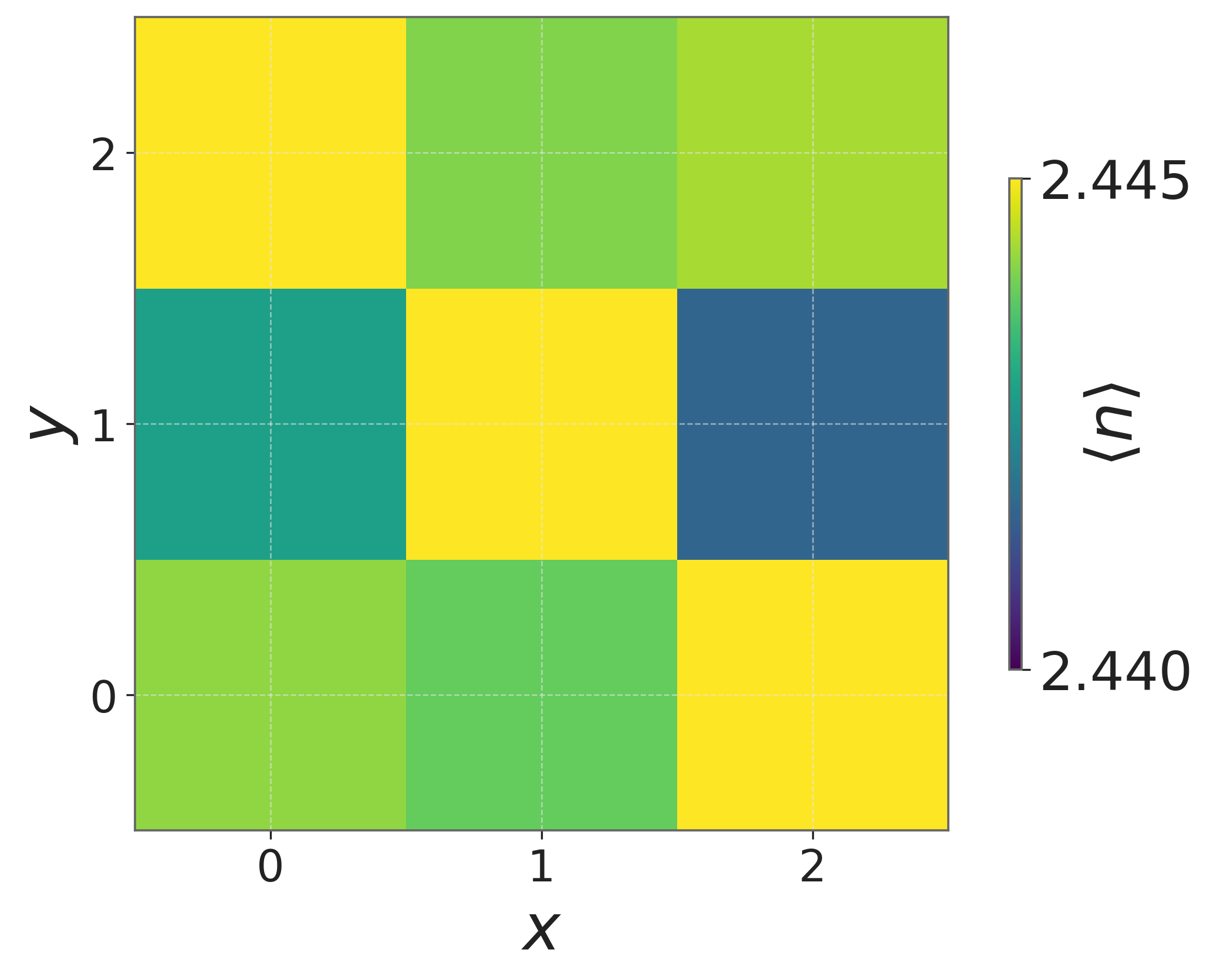}
    \end{minipage}
    \caption{
    Representative site-resolved density profiles in the non-integer filling DC regime. The $4\times3$ cluster (left) shows an approximately uniform density distribution, whereas the $3\times3$ cluster (right) develops a weak site-dependent density modulation.
    }
    \label{fig:2d_density_profiles}
\end{figure*}

In this appendix, we examine the density distribution of the non-integer DC phase.
Figure.~\ref{fig:2d_density_profiles} compares representative site-resolved density profiles obtained from the $4\times3$ and $3\times3$ clusters. The $4\times3$ result remains uniform 

\onecolumngrid

\twocolumngrid

\noindent across the cluster. In contrast, the $3\times3$ result shows a small variation of the density between different sites. The magnitude of this modulation is small, however, and the limited spatial extent of the cluster does not allow us to determine whether it develops into a well-defined periodic density pattern for larger systems.

This behavior differs from the 1D results, where the non-integer filling phase shows a clear charge-density-wave order, as in Fig.~\ref{fig:1d_density_wave_main}. The present 2D cluster results do not show equally clear evidence of such a density pattern. Although the $3\times3$ cluster develops a weak density modulation, its spatial structure cannot be established from the available system size. Calculations with larger cluster sizes are thus required to resolve the pattern in the density distribution of this quantum phase.

\bibliography{tilted_bhm}
\end{document}